\documentclass[a4paper,11pt]{article}
\pdfoutput=1 

\usepackage{jheppub} 

\usepackage[T1]{fontenc} 
\usepackage{braket}
\usepackage{xcolor}
\graphicspath{{img/}} 

\title{\boldmath Monopole operators and criticality of $(2+1)d$ self-dual Chern-Simons-Higgs transitions}

\author[1,2,3]{Matthew Blakeney,}

\author[1]{Chong Wang,}

\author[4,5]{Yunchao Zhang}

\affiliation[1]
{Perimeter Institute for Theoretical Physics, Waterloo, Ontario, Canada N2L 2Y5
}
\affiliation[2]{Department of Physics and Astronomy,
University of Waterloo, Waterloo, ON, Canada}
\affiliation[3]{Rudolf Peierls Centre for Theoretical Physics, Parks Road, Oxford, OX1 3PU, United Kingdom}
\affiliation[4]{Department of Physics, Massachusetts Institute of Technology, Cambridge, MA 02139}
\affiliation[5]
{Department of Physics, Cornell University, Ithaca, New York 14853, USA}

\emailAdd{matthew.blakeney@physics.ox.ac.uk}
\emailAdd{cwang4@pitp.ca}
\emailAdd{yunchaoz@cornell.edu}

\abstract{
Monopole operators encode nonperturbative information about quantum field theories and play a central role in determining the stability
of infrared fixed points. 
We study monopole operators in $(2+1)$-dimensional $\mathrm{SO}(4)_{k,-k}$ Chern-Simons-Higgs theories with $N_b$ flavors of fundamental real scalars, motivated by the continuum description of the self-dual toric-code transition. 
Using the state-operator correspondence and a large-$N_b$ expansion at fixed $\kappa=k/N_b$,
we compute leading-order monopole scaling dimensions in low-lying flux sectors and derive their large-$\kappa$ and large-flux asymptotics.
The magnetic $\mathbb{Z}_2$ symmetry of the gauge theory is identified with  the self-duality symmetry of the toric code, which forbids
odd-monopole perturbations at the self-dual transition.
For $N_b=1$, we also discuss a semi-analytic large-$k$ expansion based on existing Monte Carlo data on the $O(4)$ Wilson-Fisher fixed point.
At the self-dual critical point $N_b=1$ and $k=2$, the leading-order extrapolations are $1.27$-$1.40$, close to existing numerical value around $1.22$. At $k=1$, our results support the conjectured infra-red duality between the $SO(4)_{1,-1}$ Chern-Simons-Higgs theory and the $3d$ Ising transition ($0.59$-$0.66$ vs. $0.52$).
We further evaluate the complete $O(N_b^0)$ Gaussian correction for the minimal $\mathbb{Z}_2$-odd and -even monopoles at $\kappa=2$. 
Our results provide dynamical insight into the universal self-dual transition and a basis for assessing monopole relevance and infrared stability across a family of non-Abelian Chern-Simons-Higgs theories.
}
\newcommand{\tr}{\operatorname{Tr}}
\newcommand{\del}{\operatorname{\partial}}
\newcommand{\sgn}{\operatorname{sgn}}
\newcommand{\ol}[1]{\overline{#1}}

\renewcommand{\det}{\operatorname{det}}
\renewcommand{\vec}[1]{\boldsymbol{#1}}

\begin{document} 
\maketitle
\flushbottom
\section{Introduction}
The spectrum of local operators is one of the most fundamental pieces of data intrinsically characterizing a conformal field theory (CFT). 
In theories with gauge fields, the set of local operators includes not only gauge-invariant operators built from the microscopic matter fields, but also disorder operators defined by prescribing singular behavior of the gauge field near the insertion point. 
In $(2+1)$ spacetime dimensions, the most important examples are monopole operators, which are commonly referred to as such because in
Euclidean signature, the gauge field singularity resembles that of a Dirac monopole.
In particular, rather than inserting an ordinary local function of the fields into the path integral, a monopole operator is defined by requiring a fixed gauge field flux through a small sphere surrounding the insertion. 
At a conformal fixed point, the state-operator correspondence maps such an insertion to a normalizable state on the spatial sphere $S^2$ with fixed magnetic flux through $S^2$ \cite{borokhov_jhep_2002,borokhov_jhep_2002b,metlitski_prb_2008}.

In addition to being part of the intrinsic CFT data of three-dimensional gauge theories, the behavior of monopole operators can determine the stability of putative infrared fixed points.
Concretely, in $(2+1)d$ Maxwell theory, the proliferation of monopoles leads to confinement \cite{polyakov_plb_1975}.
The addition of matter fields increases the monopole operator scaling dimensions, and if all monopole operators are irrelevant, one can obtain a deconfined quantum critical theory in the IR. 
In spin systems, 
monopole operators can be order parameters for second order phase transitions beyond the conventional Landau-Ginzburg-Wilson-Fisher paradigm \cite{read_prl_1989,read_prb_1990,senthil_sci_2004,senthil_prb_2004,alicea_prb_2008,kaul_prl_2012,pujari_prl_2013,song_nat_2019,song_prx_2020,zhang_scipost_2025,zhang_prb_2026}.
Furthermore, monopole operators often contain information that is invisible in the perturbative local Lagrangian description. 
In particular, the quantum numbers of monopoles can probe the 't Hooft anomalies of a field theory or lattice system \cite{zou_prx_2021,zhang_scipost_2026,zhang_arxiv_2026}. 
Lastly, monopole operators can be studied in numerical simulations \cite{karthik_prd_2019,budaraju_prb_2023,karthik_prd_2024} and conformal bootstrap \cite{chester_jhep_2016,li_jhep_2022,he_scipost_2022,albayrak_prd_2022} (most notably in QED$_3$) as a way to study strongly coupled conformal gauge theories.

These characteristics make monopole operators especially powerful in the study of unconventional phase transitions and CFTs in $(2+1)d$.
In this paper, we study monopole operators in the context of a proposed continuum description of the self-dual phase transition of the toric code \cite{kitaev_annals_2003}. The toric code is the paradigmatic example of $\mathbb{Z}_2$ topological order ($\mathbb{Z}_2$ gauge theory) in $(2+1)d$.
By turning on a magnetic field,
one can drive the system through a continuous phase transition 
(known as the Ising$^*$ \cite{wegner_journalmathphys_1971,fradkin_prd_1979} quantum critical point) into a topologically trivial phase, via the proliferation
of either the electric ($e$) or magnetic ($m$) anyon quasiparticle.
The $e$ and $m$ anyons are bosonic with mutual semionic statistics and a fermionic bound state ($f=e\times m$).
Together, they generate the $\mathbb{Z}_2\times\mathbb{Z}_2$ $1$-form symmetry group of the toric code.
The toric code also has a $\mathbb{Z}_2$ global
self-duality symmetry exchanging ($e$) and ($m$), analogous to electric-magnetic duality
in $(3 + 1)d$ Maxwell theory. 
Along the self-dual line, upon tuning the gaps of both $e$ and $m$ particles to zero at the same
time, the resulting transition is expected to be unconventional. 
Numerical studies \cite{vidal_prb_2009,tupitsyn_prb_2010,wu_prb_2012,somoza_prx_2021,oppenheim_prr_2024} indicate that the transition at this self-dual point is continuous and separates the toric-code phase from a topologically trivial phase in which the self-duality symmetry is spontaneously broken.
The self-dual transition can be realized by deforming the toric code Hamiltonian $H_{TC}$
\begin{equation}
    H_{TC}\rightarrow H_{TC}-h\sum_{\langle ij\rangle} \left(\sigma_{\langle ij\rangle}^x+ \sigma_{\langle ij\rangle}^z\right),
\end{equation}
where $\langle ij\rangle$ labels the edges of the lattice, and $\sigma^{x,z}$ pair create the $e$ and $m$ anyons.

Recently, a Chern-Simons-Higgs (CSH) continuum field theory was proposed to describe this transition \cite{ji_prl_2026}. The theory contains an $SO(4)$ gauge field coupled to a real scalar field in the vector representation, with action

\begin{equation}
    S=\int d^3x\sqrt{g}\left[(D_A\Phi)^2+r\Phi^2+\lambda \Phi^4+\frac{1}{e^2}\mathrm{tr}F^2\right]
+iCS[A]_{2,-2}.
\end{equation}
Using
\begin{equation}
    SO(4)\simeq \frac{SU(2)_L\times SU(2)_R}{\mathbb Z_2},
\end{equation}
the $SO(4)_{2,-2}$ Chern-Simons term $CS[A]_{2,-2}$ denotes that the two $SU(2)_{L/R}$ factors carry independent Chern-Simons terms of levels $\pm 2$, respectively. 

A central feature of this proposal is the identification of the toric-code self-duality symmetry with a magnetic-flux symmetry of the SO(4) gauge theory. Since
\begin{equation}
\pi_1(SO(4))=\mathbb{Z}_2,
\end{equation}
$SO(4)$ gauge configurations on a closed two-sphere have a conserved $\mathbb{Z}_2$ magnetic flux, measured by the second Stiefel-Whitney class of the $SO(4)$ gauge field, $w_2(A)$. 
Coupling this symmetry to a background $\mathbb{Z}_2$ gauge field $A^{\mathbb{Z}_2}$ gives the topological term

\begin{equation}
    i\pi\int A^{\mathbb{Z}_2}\cup w_2(A).
\end{equation}

The local operators charged under this $\mathbb{Z}_2$ magnetic symmetry are precisely the $SO(4)$ monopole operators. Thus, in the proposed continuum description, the monopole operator is naturally identified with the leading operator in the odd sector of the toric code’s self-duality. 

The goal of this work is to compute the large-$N_b$ scaling dimensions of these monopole operators by generalizing the CSH theory to $N_b$ flavors of fundamental bosons and CS levels $SO(4)_{k,-k}$. In addition to the leading saddle-point result for general low-lying GNO sectors, we evaluate the complete Gaussian $\mathcal O(N_b^0)$ correction for the minimal $\mathbb Z_2$-odd monopole at $q_L=q_R=1/2$ and the minimal $\mathbb Z_2$-even monopole at $q_L=q_R=1$, both at $\kappa=2$.

To our knowledge, this is the first complete Gaussian $\mathcal O(N_b^0)$ calculation of a monopole scaling dimension in a non-Abelian Chern-Simons theory: the non-Abelian gauge fluctuations and nonzero Chern-Simons levels are treated together.\footnote{Previous Gaussian calculations considered non-Abelian gauge theories with fermionic matter and no Chern-Simons term \cite{dyer_arxiv_2013}, or Abelian scalar QED$_3$ with a Chern-Simons coupling \cite{chester_jhep_2021,chester_arxiv_2026}.}
As in \cite{metlitski_prb_2008,dyer_arxiv_2013,pufu_jhep_2013,pufu_prd_2014,dyer_jhep_2015,boyack_prx_2022}, we will use the state-operator correspondence to calculate the scaling dimension (see \cite{murthy_nuclphysb_1990} for an earlier approach to calculating monopole scaling dimensions).
This calculation is also of interest as an investigation into a non-Abelian Chern-Simons theory. While scaling dimensions for operators in the zero monopole sector have been calculated in various limits (such as the 't Hooft limit or large $N_b$)  using Feynman diagram expansions \cite{giombi_europhysjournc_2012,gurari_jhep_2013,chester_jhep2_2016,choudhury_jhep_2018}, the situation is considerably more difficult in the presence of disorder operators such as monopoles, which do not admit simple expressions
in terms of the fundamental fields of the theory. 

Monopole scaling dimensions have also been studied in Abelian Chern-Simons-matter theories \cite{chester_jhep_2018,chester_jhep_2021,shi_prb_2025} and in non-Abelian $U(N)_k$ Chern-Simons-fermion theories in the planar limit \cite{radicevic_jhep_2016}.
The $SO(4)_{2,-2}$ theory therefore provides a useful platform for understanding monopole operators in non-Abelian CSH theories.

The rest of the paper is organized as follows. In Section~\ref{sec:CSH_theory}, we review CSH theory and its relation to the self-dual toric-code transition, discuss GNO monopole backgrounds for $SO(4)$, and review the state-operator correspondence. In Section~\ref{sec:leading_order_calc}, we derive the leading large-$N_b$ monopole free energy and study its large-$\kappa$ and large-flux limits. In Section~\ref{sec:first_order}, we evaluate the first subleading correction for the minimal $\mathbb Z_2$-odd and -even monopoles, and in Section~\ref{sec:largek} we consider a complementary expansion at large $k$ and fixed $N_b=1$. In Section~\ref{sec:discussion}, we compare the results with numerical and duality expectations and discuss the convergence of the large-$N_b$ expansion.

\section{The Chern-Simons-Higgs (CSH) Field Theory}
\label{sec:CSH_theory}
We will consider a field theory inspired by the self-dual confinement transition of the toric code \cite{ji_prl_2026},

\begin{equation}
\label{eq:action}
    S=\int d^3x\; \sqrt{g}\left[\sum_{b=1}^{N_b} (D_{\mu}\phi_{b})^2+r\phi^2+\lambda \phi^4+\frac{1}{e^2}\tr F^2\right]+i CS[A]_{k,-k}.
\end{equation}
Our conventions are outlined in Appendix~\ref{app:conventions}.
Note that despite the Chern-Simons term, the above theory hosts a time reversal symmetry $\mathcal{T}$ that exchanges $SU(2)_{L}\leftrightarrow SU(2)_R$ and acts on the scalar as an improper rotation,
\begin{equation}
        ({\phi_b}_1,{\phi_b}_{2,3,4})\rightarrow(-{\phi_b}_1,{\phi_b}_{2,3,4}).
\end{equation}
The $\pi_1(SO(4))=\mathbb{Z}_2$ magnetic flux symmetry will be reviewed in a later subsection.

To begin, we briefly review how the CSH theory at $N_b=1$ and $k=2$ reproduces the self-dual toric code transition (other values of $k$ are discussed in \cite{ji_prl_2026}). 
For $r>0$, the scalar is massive and the low-energy theory is pure $SO(4)_{{2,-2}}$ Chern-Simons theory.
Each $SU(2)_{\pm 2}$ realizes a non-Abelian Ising-like topological order (with $\theta_\sigma=e^{\pm3\pi i/8}$, rather than the Ising value $e^{\pm\pi i/8}$), with total anyon content $\{1,\sigma,\psi\}\times\{1,\overline{\sigma},\overline{\psi}\}$.
The effect of quotienting out the $\mathbb{Z}_2$
center in the gauge group is to condense the $\psi\times\overline{\psi}$ anyon (equivalently, gauging the $\mathbb{Z}_2$ $1$-form symmetry generated by the $\psi\times\overline{\psi}$ 
topological line).
The resulting state is nothing more than the toric code, with the identifications
\begin{equation}
    \psi\sim\overline{\psi}= f,\quad \sigma\overline{\sigma}=e\oplus m.
\end{equation}
To verify the $\mathbb{Z}_2$ flux symmetry indeed exchanges $e$ and $m$, one can gauge the symmetry and obtain a double-Ising-like topological order; this is the expected outcome of gauging the $e$--$m$ exchange symmetry of the toric code.
For $r<0$, the scalar $\phi$ condenses and Higgses $SO(4)$ down to $SO(3)$,
descending from the diagonal $SU(2)\subset SU(2)_L\times SU(2)_R$. The two Chern-Simons terms then cancel, leaving $SO(3)$ Yang-Mills in the infrared, which is topologically trivial and gapped, with spontaneously broken $\mathbb{Z}_2$ flux symmetry. In this way, the $SO(4)_{2,-2}$ CSH theory naturally reproduces the phase diagram expected at the self-dual toric-code transition.

We will also briefly comment on the critical point, at which $r=0$.
The critical point requires tuning $r$ to a critical $r_c(e^2,\lambda)$.
Under some basic assumptions, namely that $\lambda\gg e^2$,\footnote{More precisely, as the system flows toward the IR, the theory should first approach the Wilson-Fisher fixed point before gauge couplings become important.} one can achieve a continuous transition from tuning $r$.
At sufficiently large Chern-Simons level $k$, the gauge fluctuations are suppressed and the boson mass operator approaches its $O(4)$ Wilson-Fisher value.\footnote{In three spacetime dimensions they are related by
\begin{equation}
    \Delta_{\phi^2}=3-\frac1\nu,\qquad
    \Delta_{\phi^2}=\Delta_{\phi^2,WF}+\mathcal O(k^{-2})
        \simeq1.66+\mathcal O(k^{-2}).
\end{equation}
The numerical toric-code estimates $\nu\sim0.65$-$0.69$ correspond to $\Delta_{\phi^2}\sim1.46$-$1.55$ \cite{somoza_prx_2021,oppenheim_prr_2024}.  Their proximity to the Wilson-Fisher values \cite{hasenbusch_jpa_2001,kos_jhep_2015} is suggestive of an effective large-$k$ approximation, which we explore in Section~\ref{sec:largek}.}

\subsection{Monopole Backgrounds}
In a $U(1)$ gauge theory with gauge field $A$, the topological global symmetry $U(1)_{top}$ has conserved current and charge,
\begin{equation}
    J^{\mu}_{top}=\frac{1}{8\pi}\epsilon^{\mu\nu\rho}F_{\nu\rho},\quad q=\frac{1}{4\pi}\int_{\Sigma}F.
\end{equation}
Dirac quantization imposes that $q\in\mathbb{Z}/2$.
The conservation of the topological current follows from the Bianchi identity $dF=0$.
The simplest such background that gives a topological charge is the $U(1)$ Dirac monopole.
A Dirac monopole of charge $q$ is given by a rotationally invariant background $\mathcal{A}$, where $\mathcal{F}=d\mathcal{A}$ integrates to $4\pi q$ over any sphere surrounding the monopole center.
Taking the center to be the origin, we have
\begin{equation}
    \mathcal{F}=q\sin \theta d\theta\wedge d\phi,\quad \mathcal{A}=q(\pm 1-\cos\theta)d\phi,\quad\theta\ne\pi (\theta\ne 0),
\end{equation}
where we have defined two patches for the gauge field that differ by a gauge transformation $\delta\mathcal{A}=2qd\phi$.
The condition for this gauge transformation to be well defined in $U(1)$ is the condition that $q\in\mathbb{Z}/2$.
Separate to the notion of quantized flux $q$, one can ask what topological
sector the Dirac monopole belongs to. 
This classification is in terms of the topology
of the map from the equator into the gauge group, given by 
$\pi_1(U(1))=\mathbb{Z}$.
For a $U(1)$ gauge group, it happens that the topological sector of the Dirac monopole is also characterized completely by $q$.

For a non-Abelian gauge group, the generalization of the Dirac monopole is a
Goddard-Nuyts-Olive (GNO) monopole \cite{wu_prd_1975,goddard_nuclphysb_1977}, obtained by embedding $U(1)$ Dirac monopoles into the Cartan subalgebra $\mathfrak{h}$ of the Lie algebra of the gauge group $G$.
This can be applied to $SO(4)$ by considering a $U(1)_{L/R}$ subgroup in each of the $SU(2)_{L/R}$.
We can construct such a monopole background
\begin{equation}
    \mathcal{A}=H(\pm 1-\cos\theta)d\phi,
\end{equation}
where $H=q_LH_L+q_RH_R$ carries charge in each $U(1)_{L/R}$ subgroup.
Writing the flux in a basis of the Cartan subalgebra is always possible due to gauge freedom.
The consistency in the overlap region implies that $q_{L/R}\in\mathbb{Z}/2$ and $q_L=q_R\pmod{1}$.
We refer to $q_{L/R}$ as the ``GNO'' charges.
Taking the Cartans along the third generators of the two factors (i.e. corresponding to $t^3=\sigma^3/2$ in each $\mathfrak{su}(2)$ of $\mathfrak{so}(4)\simeq\mathfrak{su}(2)_L\oplus\mathfrak{su}(2)_R$), we have a Cartan basis given by
\begin{equation}
    H_{L,R}=\frac{1}{2}(\pm T^{34}-T^{12}).
\end{equation}
Here $T^{AB}$ are the $SO(4)$ generators of Appendix~\ref{app:conventions}.
An additional freedom comes from the Weyl group, which switches the signs of the GNO charges.
We will fix $q_{L/R}\ge 0$.
It is important to note that for $SO(4)$, the GNO charges provide a finer classification of monopole operators than the topological charge $\pi_1(SO(4))=\mathbb{Z}_2$.
In other words, there are infinitely many GNO charge configurations that belong to the same topological sector, carrying the same $\mathbb{Z}_2$ monopole flux.
The half-integer GNO charges correspond to topologically nontrivial $SO(4)$ monopoles.

\subsection{Relating flux backgrounds to quantum operators}
To relate the classical background to a quantum operator, we note that for the classical monopole backgrounds described, the gauge field has a localized singularity. 
Therefore, one can define a local disorder operator associated to a monopole background by requiring the gauge field approaches the classical configuration near the operator insertion point.
At large $N_b$, the theory becomes weakly coupled and gauge fluctuations are suppressed.
Consequently, the monopole operator approaches an energy eigenstate, from which we can find the scaling dimension through the state-operator correspondence \cite{metlitski_prb_2008,dyer_arxiv_2013}.
In this context, observe that the scaling dimension is related to the ground state free energy in the presence of a GNO flux and can be found through performing the path integral on $S^2\times S_{\beta}^1$, with metric $ds^2=d\theta^2+\sin^2\theta d\phi^2+d\tau^2$,
\begin{equation}
\begin{gathered}
    F_q(\beta)\equiv-\beta^{-1}\log Z_q(\beta),\qquad
    \Delta_q=\lim_{\beta\rightarrow\infty}\big[F_q(\beta)-F_0(\beta)\big],
\end{gathered}
\end{equation}
where $Z_q$ is the partition function with GNO flux $q\equiv(q_L,q_R)$ and $F_0$ is the vacuum ($q=0$) free energy. Throughout, $F$ denotes a free energy at finite $\beta$ and $\Delta$ its vacuum-subtracted $\beta\rightarrow\infty$ limit.
For a given charge configuration, we study the fixed-$\kappa$ expansion
$F_q=N_bF_q^{(0)}+F_q^{(1)}+\mathcal{O}(N_b^{-1})$, and correspondingly $\Delta_q=N_b\Delta_q^{(0)}+\Delta_q^{(1)}+\mathcal{O}(N_b^{-1})$ with $\Delta_q^{(n)}=\lim_{\beta\rightarrow\infty}[F_q^{(n)}-F_0^{(n)}]$.
The leading term is obtained from the saddle point, while the Gaussian fluctuation determinant gives $F_q^{(1)}$.

In the above, we have compactified the Euclidean time direction along $S^1_{\beta}$, equivalent to placing the theory at a finite temperature $T=\beta^{-1}$.
This captures the contribution of low-lying states to the vacuum \cite{chester_jhep_2018,chester_jhep_2021}, which is necessary as the monopole state carries a gauge charge induced by the Chern-Simons terms, which must be screened by the matter fields.
This appropriate ``dressing'' of the monopole operator by matter fields is constrained by the saddle point condition of the holonomy of the gauge field
on $S^1_{\beta}$, and is necessary for such calculations in Chern-Simons theories.
Physically, the result of using $S^1_{\beta}$ is a thermal partition function of GNO monopole states with matter dressing incorporated. 
Then, taking the $\beta\rightarrow\infty$ limit yields $Z_q/Z_0\simeq e^{-\beta\Delta_q}$, with $\Delta_q$ being the scaling dimension of the lightest
disorder operator in this GNO class.

Finally, we remark that, most likely, not all GNO monopoles may correspond to distinct disorder operators, even in the large $N_b$ limit.
In particular, even if the Dirac backgrounds are classical saddles, they may not be stable in the presence of quantum fluctuations. 
GNO monopole configurations are rotationally symmetric and invariant under conformal inversions, which guarantees they will be a saddle point on any conformally flat
space.
However, they may not be local minima of the action, which means certain GNO monopoles are unstable.
This can be diagnosed by analyzing the positive-definiteness of the effective action of gauge fluctuations for a given set of GNO charges \cite{dyer_arxiv_2013}, which we will not consider in this work. 
Furthermore, as mentioned earlier, the GNO
monopoles are not all topologically protected.
However, as was found for many-flavor QCD$_3$ \cite{dyer_arxiv_2013},
even though the GNO classification can be overly refined, GNO monopoles with small
amounts of flux appear to have well-defined scaling dimensions with no
indication of instabilities.

\section{Leading order free energy}
\label{sec:leading_order_calc}
Taking Eq.~\eqref{eq:action},
we will assume that at large $N_b$, the theory flows to a CFT when $r$ is tuned to a critical value and $e^2\rightarrow \infty$. 
We now perform a Hubbard-Stratonovich transformation by introducing a dynamical field $\mu$, decoupling the quartic interaction.
In the conformally flat background we are considering, the full theory is given by
\begin{equation}
    S[\phi,A,\mu]=\int d^3x\sqrt g\,
       \sum_{b=1}^{N_b}\left[(D_\mu\phi_{b})^2
           +\left(\frac14+\mu\right)\phi_{b}^2\right]
       +iCS[A]_{k,-k}.
\end{equation}
In the above, we have made explicit a conformal mass $\frac{\mathcal{R}}{8}\phi^2=\frac{1}{4}\phi^2$, where $\mathcal{R}$ is the Ricci scalar for $S^2\times S^1_{\beta}$.
We will study the above with GNO flux $q_{L/R}$ threaded through $S^2$.
We take $A=\mathcal{A}+a$ and $\mu=\mu_*+i\sigma$, expanding fluctuations on top of the saddle point values of $A$ and $\mu$.
The saddle point, $\mathcal{A}=\sum_{s=L,R}\mathcal{A}_sH_s$, is the GNO monopole of Section~\ref{sec:CSH_theory} with a constant holonomy around $S^1_\beta$,
\begin{equation}
        \mathcal A_{s,\tau}=-i\alpha_{s},\qquad
        \mathcal F_{s,\theta\phi}=q_{s}\sin\theta,\qquad
        \alpha_{s}\equiv i\beta^{-1}\int_{S^1_\beta}\mathcal A_{s},
\end{equation}
where we have denoted $\alpha_s$ to be the holonomy of the gauge field.
Intuitively, $\alpha_s$ acts as a chemical potential for the bosonic matter fields.
For convenience, we drop the asterisk on $\mu$ in this section, in addition to dropping the flavor index $b$ on $\phi$ (the subscript on $\phi$ will instead denote the $SO(4)$ index).
After integrating out the matter fields, the action is proportional to $N_b$ and $k$, so we use the saddle point approximation to find
\begin{equation}
\label{eq:f^0_q}
    F_q^{(0)}(\mu,\alpha)=\frac{\beta^{-1}}{2}\operatorname{Tr}\log \left[-(\partial_{\mu}-i\mathcal{A}_{\mu})^2+\frac{1}{4}+\mu\right]-\kappa(\alpha_Lq_L-\alpha_Rq_R),
\end{equation}
where we have defined $\kappa\equiv k/N_b$ to be the inverse 't Hooft parameter.
To evaluate the Chern-Simons term, we have extended $S^2\times S_{\beta}^1$ to the four-manifold $S^2\times D^2_{\beta}$ so that 
\begin{equation}
    \frac{ik}{4\pi}\int_4\tr_2(F_L\wedge F_L)  
      =k\alpha_L\beta q_L.
\end{equation}
Note that the GNO monopole configuration causes the saddle point gauge field to act as a $U(1)$ flux for two complex fields $\Phi_{\pm}=\phi_{1,3}\mp i\phi_{2,4}$.
In each sector, we have that 
\begin{equation}
    (D_{\mu}\phi)^2=\sum_{i=\pm}|(\del_{\mu}-i\mathcal{A}_{i,\mu})\Phi_i|^2.
    \label{eq:Phi_pm_initial}
\end{equation}
The two complex matter sectors see effective monopole charges $q_{\pm}=(q_L\pm q_R)/2$ and holonomies $\alpha_{\pm}=(\alpha_L\pm\alpha_R)/2$.
We can then rewrite the free energy in Eq.~\eqref{eq:f^0_q}
as
\begin{equation}
        F_q^{(0)}(\mu,\alpha)=\beta^{-1} \sum_{i=\pm}\operatorname{Tr}\log \left[-(\partial_{\mu}-i\mathcal{A}_{i,\mu})^2+\frac{1}{4}+\mu\right]-\kappa(\alpha_Lq_L-\alpha_Rq_R).
\end{equation}
We have that the eigenvalues of the above operator on $S^2\times S^1_{\beta}$ with flux $4\pi q$ can be given in terms of the spherical monopole harmonics $Y_{qlm}$ \cite{wu_nuclphysb_1976,wu_prd_1977},
\begin{equation}
\left(-(\partial_\mu-i\mathcal{A}_{\pm,\mu})^2+\frac{1}{4}+\mu\right)Y_{q_{\pm}lm}e^{-i\omega_n \tau}=
\left((\omega_n-i\alpha_{\pm})^2+E_{l,q_{\pm}}(\mu)^2\right)Y_{q_{\pm}lm}e^{-i\omega_n \tau},
\end{equation}
where 
\begin{align}
    E_{l,q}(\mu)&=\sqrt{(l+1/2)^2-q^2+\mu},\\
    \alpha_{\pm}&=\frac{\alpha_L\pm \alpha_R}{2},
\end{align} and the bosonic Matsubara frequencies are $\omega_n=2\pi n\beta^{-1}$ with $n\in\mathbb{Z}$.
For either sign of the effective charge, the monopole harmonics exist for $l=|q|,|q|+1,\ldots$, with degeneracy $d_l=2l+1$.
We now obtain
\begin{align}
        F_q^{(0)}(\mu,\alpha)&=-2\kappa(\alpha_-q_++\alpha_+q_-)+\beta^{-1}\sum_{i=\pm}\sum_{l\ge q_i}\sum_{\omega_n}d_l \log\left[(\omega_n-i\alpha_{i})^2+E_{l,q_i}(\mu)^2\right]\\
        &=-2\kappa(\alpha_-q_++\alpha_+q_-)+\beta^{-1}\sum_{i=\pm}\sum_{l\ge q_i}d_l \log\left[2(\cosh(\beta E_{l,q_i}(\mu))-\cosh(\beta\alpha_i))\right].
\end{align}
The sum over $l$ is divergent and requires a regularization scheme.
In the absence of a Chern-Simons coupling, the holonomy saddle is $\alpha_\pm=0$.  The matter contribution is then a sum of two scalar-QED-type spectral contributions with charges $q_\pm$, coupled through the common mass saddle $\mu$.
In the CSH theory, the full saddle point equations take the form
\begin{align}
    \del_{\alpha_{\pm}}F_q^{(0)}(\mu,\alpha)&=\sum_{l\ge q_{\pm}}\frac{-d_l\sinh(\beta\alpha_{\pm})}{\cosh(\beta E_{l,q_{\pm}}(\mu))-\cosh(\beta\alpha_{\pm})}-2\kappa q_{\mp}=0,\\
    \del_{\mu}F_q^{(0)}(\mu,\alpha)&=\sum_{i=\pm}\sum_{l\ge q_i}\frac{d_l\sinh(\beta E_{l,q_i}(\mu))}{\cosh(\beta E_{l,q_i}(\mu))-\cosh(\beta\alpha_i)}\frac{1}{2E_{l,q_i}(\mu)}=0.
    \label{eq:mu_saddle_finite_beta}
\end{align}
For $\beta|x|\gg1$, $\cosh(\beta x)\simeq\frac12e^{\beta|x|}$ and $\sinh(\beta x)\simeq\frac12\sgn(x)e^{\beta|x|}$; the common factors cancel in the saddle equation.  When $\kappa q_\mp\ne0$, the physical holonomy branch has $\sgn(\alpha_\pm)=-\sgn(\kappa q_\mp)$ \cite{chester_jhep_2021}, and the first saddle equation yields
\begin{align}
    2\kappa q_{\mp}&\approx\sum_{l\ge q_{\pm}}\frac{\sgn(\kappa q_{\mp})d_l}{e^{-\beta|\alpha_{\pm}|+\beta E_{l,q_{\pm}}(\mu)}-1}
    \\
    \implies \alpha_{\pm}&=-\sgn(\kappa q_{\mp})\left(E_{q_{\pm},q_{\pm}}(\mu)+\beta^{-1}\log\frac{\xi_{\pm}}{1+\xi_{\pm}}\right)+\mathcal{O}\left(e^{-\beta(E_{q_{\pm}+1,q_{\pm}}(\mu)-E_{q_{\pm},q_{\pm}}(\mu))}\right),
    \label{eq:alpha_saddle_sol}
\end{align}
where $\xi_{\pm}\equiv2|\kappa q_{\mp}|/d_{q_\pm}$.  If $\kappa q_\mp=0$, the corresponding holonomy is instead $\alpha_\pm=0$ exactly.
Returning to the saddle point for $\mu$, we then find
\begin{equation}
    \sum_{i=\pm}\left(\frac{\xi_i d_{q_i}}{E_{q_i,q_i}(\mu)}
    +\sum_{l\ge q_i}\frac{d_{l}}{E_{l,q_i}(\mu)}\right)=0.
\end{equation}
The above sum can be $\zeta$-function regularized.
To begin, we use that
\begin{equation}
    \sum_{l\ge q}\frac{d_{l}}{E_{l,q}(\mu)}=2\del_{\mu}\left(\sum_{l\ge q}d_lE_{l,q}(\mu)\right).
\end{equation}
We also rewrite
\begin{equation}
    \sum_{l\ge q}d_lE_{l,q}(\mu)=\sum_{l\ge q}\left[d_lE_{l,q}(\mu)-2(l+1/2)^2+(q^2-\mu)\right]+\sum_{l\ge q}\left[2(l+1/2)^2-(q^2-\mu)\right].
\end{equation}
In terms of the Hurwitz-$\zeta$ function, 
\begin{equation}
\zeta (s,a)=\sum _{n=0}^{\infty }{\frac {1}{(n+a)^{s}}},
\end{equation}
we have
\begin{equation}
    \sum_{l\ge q}d_lE_{l,q}(\mu)
    =\sum_{l\ge q}\left[d_lE_{l,q}(\mu)-2(l+1/2)^2+(q^2-\mu)\right]
    -q\mu+\frac{q(1+2q^2)}{6}.
    \label{eq:leading_zeta_even}
\end{equation}
so the saddle point equation for $\mu$ becomes, up to local counterterms,
\begin{equation}
    \sum_{i=\pm}\left(\frac{\xi_i d_{q_i}}{E_{q_i,q_i}(\mu)}
    +\sum_{l\ge q_i}\left(\frac{d_{l}}{E_{l,q_i}(\mu)}-2\right)-2q_i\right)=0.
    \label{eq:mu_saddle}
\end{equation}
For generic choice of $q_{\pm}$, the sum must be done numerically to find $\mu$.
For each configuration, one can solve the above for $\mu$ and plug back into the free energy to find
\begin{align}
    F_q^{(0)}(\mu,\alpha)
       &=-2\kappa(\alpha_-q_++\alpha_+q_-)
       +\frac1\beta\sum_{i=\pm}\sum_{l\ge q_i}d_l
       \log\left[2\bigl(\cosh(\beta E_{l,q_i})-\cosh(\beta\alpha_i)\bigr)\right].
\end{align}
For the vacuum ($q_\pm=\mu=\xi_\pm=0$), every regularized summand $(2l+1)(l+\tfrac12)-2(l+\tfrac12)^2$ vanishes, so $\lim_{\beta\to\infty}F_0^{(0)}=0$ and $\Delta_q^{(0)}=\lim_{\beta\to\infty}F_q^{(0)}$.
Taking the infinite $\beta$ limit yields
\begin{align}
    &\Delta_q^{(0)}=\lim_{\beta\to\infty}F_q^{(0)}(\mu,\alpha)
       \nonumber\\
       &=\sum_{i=\pm}\left[\xi_i d_{q_i}E_{q_i,q_i}
                      +\sum_{l\ge q_i}d_lE_{l,q_i}\right]\\
       &=\sum_{i=\pm}\Bigg\{\xi_i d_{q_i}E_{q_i,q_i}
                    -q_i\mu+\frac{q_i(1+2q_i^2)}{6}+\sum_{l\ge q_i}
                \left[d_lE_{l,q_i}-2(l+\tfrac12)^2+q_i^2-\mu\right]\Bigg\}.
\end{align}
Here we have written $E_{l,q_i}\equiv E_{l,q_i}(\mu)$, and the second and third lines are evaluated on the zero-temperature holonomy saddle.

In Table~\ref{tab:monopole_dimensions}, we tabulate this sum for a few values of $(\kappa,q_L,q_R)$.
The quantity $\Delta_q^{(0)}$ is the coefficient of the leading term in the scaling dimension,
$\Delta_q=N_b\Delta_q^{(0)}+\Delta_q^{(1)}+\mathcal O(N_b^{-1})$.

\begin{table}[t]
\centering
\begin{tabular}{|c|c|}
\hline
$(\kappa,q_L,q_R)$ & $\Delta^{(0)}$ \\
\hline
$\left(2,\frac{1}{2},\frac{1}{2}\right)$ & $1.400$\\
$\left(2,1,0\right)$ & $4.220$\\
$\left(2,1,1\right)$ & $3.388$ \\
$\left(1,\frac{1}{2},\frac{1}{2}\right)$ & $0.657$ \\
$\left(1,1,0\right)$&  $2.000$ \\
$\left(1,1,1\right)$ & $1.491$\\
\hline
\end{tabular}
\caption{Leading coefficients $\Delta^{(0)}$ in $\Delta=N_b\Delta^{(0)}+\mathcal O(N_b^0)$ for representative fixed $\kappa=k/N_b$ and GNO charges.}
\label{tab:monopole_dimensions}
\end{table}

\subsection{The large $\kappa$ limit}
\begin{figure}[h]
\centering
\includegraphics[width=0.65\textwidth]{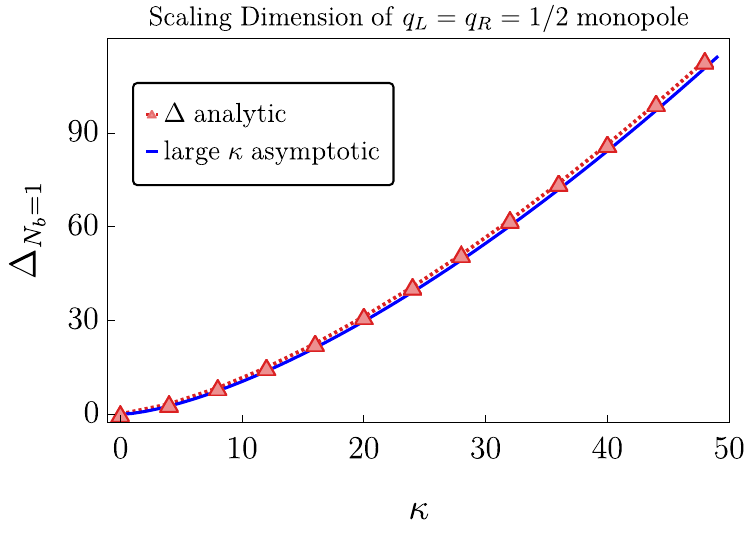}
\caption{Saddle-point solution for the leading $\mathbb{Z}_2$-odd monopole as a function of $\kappa$ compared to the large-$\kappa$ asymptotic form $\frac{2\sqrt{2}}{3}\left((q_++q_-)\kappa\right)^{3/2}$.}
\label{fig:large_k}
\end{figure}

In the large $\kappa$ limit, we can obtain some analytic results for the monopole scaling dimensions.
For this subsection we choose the $L\leftrightarrow R$ representative with $q_\pm\ge0$ without loss of generality.
In such a case the saddle point equation for $\mu$, Eq.~\eqref{eq:mu_saddle} can be approximated by an integral and takes the form
\begin{align}
    &\sum_{i=\pm}\left(\frac{\xi_i d_{q_i}}{E_{q_i,q_i}}
    +\sum_{l\ge q_i}\left(\frac{d_{l}}{E_{l,q_i}}-2\right)-2q_i\right)\nonumber\\
    &\approx    \sum_{i=\pm}\left(\frac{\xi_i d_{q_i}}{E_{q_i,q_i}}
    +\int_{q_i}^\infty dl\;\left(\frac{d_{l}}{E_{l,q_i}}-2\right)-2q_i\right)=0.
\end{align}
Expanding the above for large $\kappa$ and using that 
\begin{equation}
    \int_{q_i}^\infty dl\; \left(\frac{2l+1}{\sqrt{\left(l+\frac{1}{2}\right)^2-q_i^2+\mu}}-2\right)=-\sqrt{4 \mu +4 q_i+1}+2 q_i+1,
\end{equation}
we find that in the large $\kappa$ limit, $\mu \sim \frac{1}{2}(q_++q_-)\kappa +\mathcal{O}(\kappa^{1/2})$, from which we obtain the relation
\begin{equation}
\begin{split}
    \Delta_q^{(0)}\simeq\sum_{i=\pm}\Bigg\{&
        2|\kappa q_{\overline i}|\sqrt\mu-q_i\mu\\
        &+\int_{q_i}^\infty dl\,
        \left[(2l+1)\sqrt{(l+\tfrac12)^2-q_i^2+\mu}
                 -2(l+\tfrac12)^2+q_i^2-\mu\right]\Bigg\},
\end{split}
\end{equation}
where $\overline i$ denotes the opposite scalar sector and only terms relevant to the leading large-$\kappa$ behavior are retained.
The above integral evaluates in leading order to $-\frac{2}{3}\mu^{3/2}$, from which we obtain
\begin{equation}
    \Delta_q^{(0)}\approx \frac{2\sqrt{2}}{3}\left((q_++q_-)\kappa\right
    )^{3/2}+\mathcal{O}(\kappa^{1/2}).
\end{equation}
We note similar $(\kappa q)^{3/2}$ scaling in scalar QED$_3$ \cite{chester_jhep_2018} and $U(N)_k$
Chern-Simons-fermion theories \cite{radicevic_jhep_2016} 
in their respective large-level limits.
The large $\kappa$ comparison is shown in Figure~\ref{fig:large_k}.

\subsection{Large $q$ limit for $q_+=q$, $q_-=0$}
\label{sec:largeq}
Another limit which allows us some analytic tractability over the scaling dimensions is the large-flux limit in the case
\begin{equation}
    q_+ = q, \qquad q_- = 0, \qquad q \gg 1 .
\end{equation}
We expect simplification in this limit as the lightest operator of a CFT charge sector is predicted to take a universal form in the large charge limit. 
For the case of a $U(1)$ global symmetry for a $(2+1)d$ CFT, this scaling dimension $\Delta$ of the lightest operator of charge $Q$ takes the general form \cite{hellermanjhep_2015,alvarez_jhep_2017,banerjee_prl_2018,cuomo_plb_2021}
\begin{equation}
    \Delta=c_{3/2} Q^{3/2}+c_{1/2}\sqrt{Q}+\cdots,
\end{equation}
for universality class-dependent constants $c_{3/2}$ and $c_{1/2}$.
Although the CSH theory only hosts a $\mathbb{Z}_2$ global symmetry instead of $U(1)$, we will find a similar scaling with $q$.\footnote{This limit should be distinguished from the usual large-global-charge limit. In the present $SO(4)$ theory the topological monopole charge is only $\mathbb Z_2$-valued, whereas the GNO charges provide a finer specification of the disorder boundary condition. Thus, increasing $q$ does not move through sectors of an increasingly large conserved charge; rather, it probes a sequence of large-flux GNO disorder operators, many of which belong to the same $\mathbb Z_2$ topological sector.
Nevertheless, the large magnetic flux itself provides a useful controlled regime to analyze the large-flux asymptotics of GNO disorder operators.}
As we will illustrate later, simple physical arguments justify this scaling.
We also remark that large $q$ is
essentially a flat space limit: in the presence of large $q$, the cyclotron radius of the effective Landau levels becomes negligible compared to the radius of $S^2$.

\begin{figure}[h]
\centering
\includegraphics[width=0.65\textwidth]{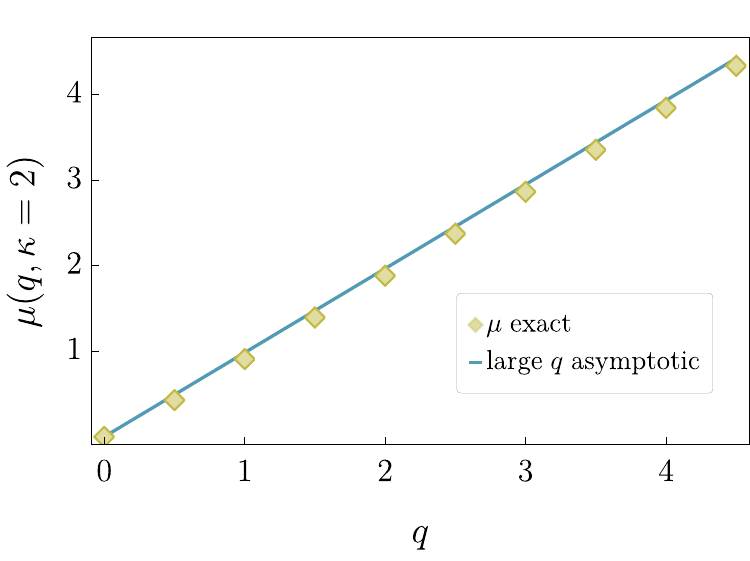}
\caption{A comparison between values of $\mu$ found by solving the saddle point Eq.~\eqref{eq:mu_saddle} and the large-$q$ scaling limit obtained from solving Eq.~\eqref{eq:large_q_a_saddle}.}
\label{fig:large_q_mu}
\end{figure}

\begin{figure}[h]
\centering
\includegraphics[width=0.65\textwidth]{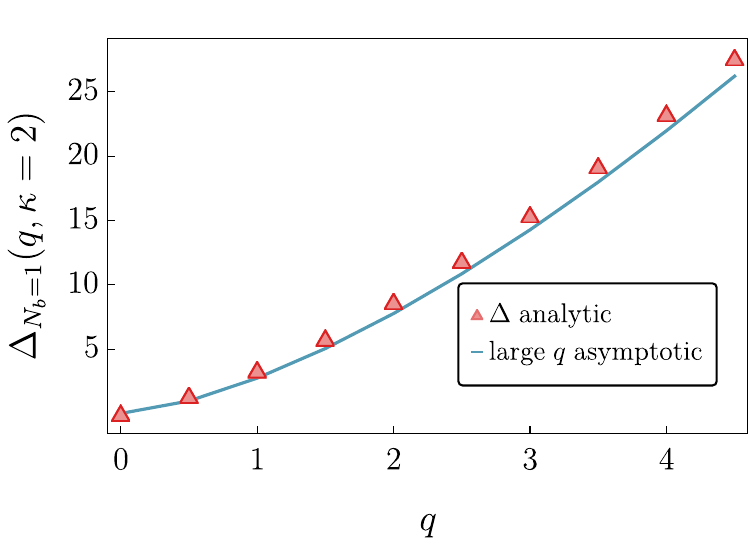}
\caption{Analytic results for the scaling dimension compared to that obtained by the large-$q$ asymptotics in Eq.~\eqref{eq:large_q_free_energy}.}
\label{fig:large_q_delta}
\end{figure}

Recall that the two complex scalar fields $\Phi_\pm$ see monopole fluxes $q_\pm$,
respectively. Thus, in the present background, $\Phi_+$ sees flux $q$, while
$\Phi_-$ sees zero flux. The Chern-Simons contribution to the leading free energy is
\begin{equation}
    -2\kappa(\alpha_- q_+ + \alpha_+ q_-)
    =
    -2\kappa q \alpha_- .
\end{equation}
Therefore the Chern-Simons term sources charge only in the $\Phi_-$ sector.
From the saddle point solutions for $\alpha_{\pm}$ in Eq.~\eqref{eq:alpha_saddle_sol}, we obtain
\begin{equation}
    \alpha_+ =0 ,
\end{equation}
while
\begin{equation}
    \xi_- = 2|\kappa|q ,
    \qquad
    \alpha_-
    =
    -\operatorname{sgn}(\kappa)
    \left[
        E_{0,0}
        +
        \frac{1}{\beta}
        \log\frac{2|\kappa|q}{1+2|\kappa|q}
    \right].
\end{equation}
Taking an appropriate scaling ansatz at large $q$, we will assume
\begin{equation}
    \mu = a q + O(q^0),
\end{equation}
with $a>0$. For the flux-$q$ sector, write $l=q+n$. At leading order in large $q$,
\begin{equation}
    E_{q+n,q}
    =
    \sqrt{q}\sqrt{2n+1+a} + O(q^{-1/2}) .
\end{equation}
One can then find the leading large-$q$ saddle equation from Eq.~\eqref{eq:mu_saddle}
\begin{equation}
    \sqrt{2}\,
    \zeta\left(
        \frac12,\frac{1+a}{2}
    \right)
    -2\sqrt a
    +\frac{2|\kappa|}{\sqrt a}
    =
    0 .
    \label{eq:large_q_a_saddle}
\end{equation}
The root of Eq.~\eqref{eq:large_q_a_saddle} determines the coefficient $a=a(\kappa)$ in the large-$q$ scaling of the
mass-squared saddle,
\begin{equation}
    \mu = a(\kappa) q + O(q^0),
\end{equation}
whose fit is shown in Figure~\ref{fig:large_q_mu}.
In terms of $a$,
the leading order scaling dimension can then be written as
\begin{equation}
    \Delta_q^{(0)}
    =
    q^{3/2}
    \left[
        2^{3/2}
        \zeta\!\left(
            -\frac12,\frac{1+a}{2}
        \right)
        -\frac{2}{3}a^{3/2}
        +2|\kappa|\sqrt a
    \right]
    + O(q^{1/2}) ,
    \label{eq:large_q_free_energy}
\end{equation}
where $a=a(\kappa)$ is determined by Eq.~\eqref{eq:large_q_a_saddle}. Further terms in the large $q$ expansion can be deduced by going to higher order for $\mu$.
The leading order result is shown in Figure~\ref{fig:large_q_delta}.

One can check the consistency of the result by extremizing the coefficient of $q^{3/2}$ in
Eq.~\eqref{eq:large_q_free_energy} with respect to $a$. Using
\begin{equation}
    \frac{\partial}{\partial a}
    \zeta\!\left(
        -\frac12,\frac{1+a}{2}
    \right)
    =
    \frac14
    \zeta\!\left(
        \frac12,\frac{1+a}{2}
    \right),
\end{equation}
one finds precisely Eq.~\eqref{eq:large_q_a_saddle}. Thus the leading large-$q$ scaling dimension
has the expected $q^{3/2}$ scaling, but with a $\kappa$-dependent coefficient.
This also agrees with the large-$\kappa$ result, including its normalization.  Expanding the Hurwitz zeta function in Eq.~\eqref{eq:large_q_a_saddle} gives $-4\sqrt a+2|\kappa|/\sqrt a\simeq0$, hence $a\sim|\kappa|/2$.
Substituting this into Eq.~\eqref{eq:large_q_free_energy} recovers $\Delta_q^{(0)}\sim(2\sqrt2/3)(|\kappa|q)^{3/2}$.
The origin of
the $q^{3/2}$ scaling arises from considering the large-flux limit; in such a limit, the Landau-level degeneracy
is of order $q$, while the characteristic energy scale is of order $\sqrt q$. 
We observe that in the $SO(4)_{k,-k}$ CSH theory, for $q_+=q$ and $q_-=0$, the
Chern-Simons-induced electric charge is screened by the zero-flux scalar sector rather than by the
large-flux scalar sector (as is the case for ordinary scalar CS-QED$_3$ \cite{chester_jhep_2018}).

\section[First subleading correction for the minimal \texorpdfstring{$\mathbb Z_2$}{Z2}-odd and -even monopoles]{First subleading correction for the minimal\\ \texorpdfstring{$\mathbb Z_2$}{Z2}-odd and -even monopoles}
\label{sec:first_order}
We now include the first correction to the saddle-point result in the fixed-$\kappa$ expansion,
\begin{equation}
    \Delta_{q_L,q_R}=N_b\Delta^{(0)}_{q_L,q_R}
    +\Delta^{(1)}_{q_L,q_R}+\mathcal O(N_b^{-1}).
    \label{eq:largeNb_expansion}
\end{equation}
We evaluate this correction for the minimal topologically nontrivial monopole,
\begin{equation}
    q_L=q_R=\frac12,\qquad\kappa=2.
    \label{eq:first_order_production_point}
\end{equation}
We do this calculation for general $q_L=q_R$ and $\kappa$, allowing us to also evaluate the minimal $\mathbb Z_2$-even monopole's correction at the end of this section.

The leading calculation treats the gauge field and the scalar mass as fixed backgrounds. For the next order in $N_b^{-1}$, we
will now expand the full action
\begin{equation}
    S[\phi,A,\mu]=\int d^3x\; \sqrt{g}\left[\sum_{b=1}^{N_b} (D_{\mu}\phi_{b})^2+(\frac{1}{4}+\mu)\phi_{b}^2\right]+i CS[A]_{k,-k}
\end{equation}
to quadratic order in fluctuations
around the saddle point
\begin{equation}
    A=\mathcal{A}+a,\quad \mu=\mu_*+i\sigma.
\end{equation}
Recall 
the saddle point gauge field background
$\mathcal A=\sum_{s=L,R}
    [-i\alpha_s d\tau+q_s(\pm1-\cos\theta)d\phi]J^3_{s},$ with the generators $J^i_{s}$ of Appendix~\ref{app:conventions}.
The leading order fluctuations vanish, as we are expanding around the saddle point.
To begin, we will separate $a$ into components $a^{s i}J^i_{s}$ where $s=L,R$ labels the $SU(2)_{L,R}$ components and $i\in\{1,2,3\}$.
We also define the saddle point covariant derivative $\ol{D}_{\mu}=\partial_{\mu}-i\mathcal{A}_{\mu}$, acting in the representation of the field it acts on.
Lastly, we define the currents
\begin{align}
\label{eq:define_current}
    J(x)&=\sum_{b=1}^{N_b}\phi_{b}^2,\\
    J_{si,\mu}&=i\sum_{b=1}^{N_b} \left(\phi_{b}^TJ^i_{s}\ol{D}_{\mu}\phi_{b}-(\ol{D}_{\mu}\phi_{b})^TJ^i_{s}\phi_{b}\right)=2i\sum_{b=1}^{N_b}\phi_{b}^TJ^i_{s}\ol{D}_{\mu}\phi_{b},
\end{align}
in addition to the seagull vertex
\begin{equation}
    \mathcal{V}_{si;tj}=\sum_{b=1}^{N_b}\phi_{b}^TJ^i_{s}J^j_{t}\phi_{b}.
\end{equation}
Expanding the fluctuation-dependent part of the action, we obtain
\begin{equation}
\begin{split}
    S_{\rm fluc}[\phi,a,\sigma]&=S[\phi,A,\mu]-S[\phi,\mathcal{A},\mu_*]\\
    &=\int d^3x\; \sqrt{g}\left[\sum_{b=1}^{N_b} ((\ol{D}_{\mu}-ia_{\mu})\phi_{b})^2-(\ol{D}_{\mu}\phi_{b})^2+i\sigma\phi_{b}^2\right]\\
    &+iCS[\mathcal{A}+a]_{k,-k}-iCS[\mathcal{A}]_{k,-k}.
    \end{split}
\end{equation}
To simplify, we use 
\begin{equation}
    ((\ol{D}_{\mu}-ia_{\mu})\phi_{b})^2-(\ol{D}_{\mu}\phi_{b})^2=i\left(\phi_{b}^T a_\mu\ol{D}_\mu\phi_{b} - ( \ol{D}_\mu\phi_{b})^T a_\mu\phi_{b}\right)-(a_{\mu}\phi_{b})^2.
\end{equation}
We will drop the transpose superscript for ease of notation.
The above can then be written as
\begin{equation}
\begin{split}
    S_{\rm fluc}[\phi,a,\sigma]=\int d^3x\; \sqrt{g}\Big[&a_{si,\mu}J^{si,\mu}+a_{si,\mu}a^{tj,\mu}\mathcal{V}_{si;tj}+\\
    &i\sigma J\Big]+iCS[\mathcal{A}+a]_{k,-k}-iCS[\mathcal{A}]_{k,-k}.
\end{split}
    \end{equation}
To quadratic order in $a$, the Chern-Simons contribution is
\begin{equation}
\begin{split}
    iCS[\mathcal{A}+a]_{k,-k}-iCS[\mathcal{A}]_{k,-k}&=\int -\frac{ik}{4\pi}\mathrm{Tr}_2\left(a_L\wedge \ol{D}_{\mu}a_L\right)+\frac{ik}{4\pi}(L\leftrightarrow R)\\
    &=\int \frac{-ik}{8\pi}\epsilon^{\mu\nu\rho}\left(a_{L i,\mu}(\ol{D}_{\nu}a_{\rho})_{L i}\right)-(L\leftrightarrow R)
    \end{split}
\end{equation}
where we have ignored terms linear in $a$. 
In the above,
the covariant derivative acts on the adjoint $a$ field as $\ol{D}_{\nu}=\del_{\nu}-i[\mathcal{A}_{\nu},\cdot]$, so that $(\ol{D}_{\nu}a_{\rho})^{\bullet}=\del_{\nu}a_{\rho}^{\bullet}+f^{\bullet bc}\mathcal{A}_{\nu}^b a^c$.
Integrating out the matter fields, the final result is that
\begin{equation}
    S_{\rm fluc}[a,\sigma]=-\log \langle e^{-S_{\rm fluc}[\phi,a,\sigma]}\rangle_0= \langle S_{\rm fluc}[\phi,a,\sigma]\rangle_0-\frac{1}{2}\langle S_{\rm fluc}[\phi,a,\sigma]^2\rangle_{0,c},
\end{equation}
which can be rewritten as
\begin{equation}
\begin{split}
    S_{\rm fluc}[a,\sigma]&=\frac12\int d^3x\,d^3y\sqrt{g_xg_y}\,
       \begin{pmatrix}a(x)&\sigma(x)\end{pmatrix}
       \mathcal M(x,y)
       \begin{pmatrix}a(y)\\\sigma(y)\end{pmatrix},\\
    \mathcal M(x,y)&=
       \begin{pmatrix}
       \mathcal K(x,y)&i\mathcal H(x,y)\\
       i\mathcal H^T(y,x)&\mathcal D(x,y)
       \end{pmatrix}.
    \label{eq:app_quadratic}
\end{split}
\end{equation}
Here the gauge leg of $\mathcal H(x,y)$ is at $x$, and
\begin{align}
    \mathcal D(x,y)&=\langle J(x)J(y)\rangle_c,\\
    \mathcal H_{sa}^\mu(x,y)&=-\langle J_{s a}^\mu(x)J(y)\rangle_c,\\
    \mathcal K^{\mu\nu}_{sa;tb}(x,y)
       &=2\delta(x,y)g^{\mu\nu}        \left\langle\mathcal{V}_{sa;tb}\right\rangle
         -\langle J_{s a}^\mu(x)J_{t b}^\nu(y)\rangle_c
         +\mathcal K^{\mu\nu}_{sa;tb;\rm CS}(x,y),
    \label{eq:app_kernel_definitions}
\end{align}
where we only take the connected components of the above correlation functions. In addition,
the $\delta$-functions defined above contain a factor of the inverse metric $g(x)^{-1/2}$.
The local Chern-Simons Hessian is given by
\begin{equation}
    \mathcal K^{\mu\nu}_{sa;tb;\rm CS}(x,y)
       =\frac{ik}{4\pi}\sgn(s)\delta_{st}
       \epsilon^{\mu\nu\rho}
       (\delta_{ab}\partial^x_\rho-\epsilon^{abc}\mathcal A_{sc,\rho}(x))
       \delta_g(x,y).
    \label{eq:app_cs_position}
\end{equation}
We have defined $\sgn(L)=1$ and $\sgn(R)=-1$.
Note the expression for $S_{\rm fluc}[a,\sigma]$ does not directly translate into the free energy, as the partition function will diverge due to flat directions originating from pure gauge modes.
We proceed by first fixing a background field gauge
\begin{equation}\label{eq:gauge_fix_background_field}
    \ol{D}_{\mu}a^{\mu}=0.
\end{equation}
While this gauge fixing condition distinguishes one gauge configuration in each gauge-equivalence class, there are still residual gauge transformations that leave $a$ fixed. 
These transformations form the isotropy group $\mathbb{H}^{(\mathcal{A})}$, with volume $V_{\mathbb{H}^{(\mathcal{A})}}$.
Using the Faddeev-Popov trick,
\begin{equation}
1=\det'(-\ol{D}_{\mu}\ol{D}^{\mu})\frac{1}{V_{\mathbb{H}^{(\mathcal{A})}}}\int dU\delta\left[\ol{D}_{\mu}a^{\mu}(U)\right],
\end{equation}
where $\det'$ is a determinant with zero modes omitted and $a(U)$ is $a$ gauge-transformed by $U$.
The resulting Faddeev-Popov contribution to the free energy comes from the ghost action
\begin{equation}
    S_{\rm FP}[\mathcal{A}]=-\tr'\log\left(-\ol{D}_{\mu}^2\right).
\end{equation}
The evaluation of this contribution and imposing the background gauge condition is outlined in Appendix~\ref{app:fp}.
In total, we obtain
\begin{equation}
    F_q=-\beta^{-1}\log Z_q=N_bF_q^{(0)}+F_q^{(1)}+\mathcal{O}(N_b^{-1}),
\end{equation}
where
\begin{align}
    F_q^{(1)}&=F_{\rm FP}[\mathcal{A}]+F_{\rm fluc}[\mathcal{A},\mu],\\
    F_{\rm fluc}[\mathcal{A},\mu]&=\frac{\beta^{-1}}{2}\tr'\log \mathcal{M}.
\end{align}
Before proceeding, we observe that the factor of $V_{\mathbb{H}^{(\mathcal{A})}}$ will contribute to the free energy at order $\beta^{-1}\log \beta$, coming from the constant $a_{\tau}$ modes that commute with the background monopole flux configuration.
More precisely, each generator of $\mathbb{H}^{(\mathcal{A})}$ contributes a factor $\propto\beta$ to $V_{\mathbb{H}^{(\mathcal{A})}}$.
This results in a subleading, temperature dependent part of the free energy, suppressed by $\beta^{-1}$.
It vanishes as $\beta\rightarrow\infty$, so it does not contribute to $\Delta_q$.

Compared to the Abelian calculation without a Chern-Simons term,
we see the non-Abelian gauge fluctuations include charged root components as well as the two neutral Cartan components; the charged components themselves see the monopole flux.
The Hubbard-Stratonovich field also remains coupled to the neutral gauge fluctuations: at equal flux, symmetry permits the two mixed kernels $\mathcal H_{\uparrow3}^B$ and $\mathcal H_{\downarrow3}^\tau$, in the combinations $a_{\uparrow/\downarrow3}=(a_{L3}\pm a_{R3})/\sqrt2$ of Appendix~\ref{app:subleading}.
Thus the neutral Gaussian integral is not a product of an independent scalar determinant and a gauge determinant.
We outline their computation in Appendix~\ref{app:subleading}.

For the numerical calculation, rotational symmetry reduces the functional determinant to small matrices, one for each external angular momentum $j$ and frequency $\omega$.  Their entries are sums over pairs of internal scalar angular momenta. 
Numerically, the task is then to compute these entries, form their determinants, and integrate the resulting logarithms over frequency. 

There are two distinct ultraviolet limits.  Within each matrix entry, some internal sums grow linearly with the cutoff. 
To regularize this,
we subtract the large-angular-momentum limit on each allowed angular-momentum sequence and restore its $\zeta$-regularized value.
For the remaining external sum and frequency integral, we use a smooth cutoff that treats large frequency and large angular momentum on the same footing.
After subtracting the analytically determined divergent terms, the desired correction is the constant approached as this cutoff is removed (more details in Appendix~\ref{app:regularization}).

The final result we obtain is
\begin{equation}
\displaystyle
    \Delta_{\frac12,\frac12}=1.40\,N_b-2.52+\mathcal O(N_b^{-1})
    \qquad(q_L=q_R=\tfrac12,\ \kappa=2).
    \label{eq:first_order_result_main1}
\end{equation}
The correction is subleading as $N_b\to\infty$, but its coefficient is large compared with the leading coefficient.  At $N_b=1$ the two-term truncation is negative and cannot be interpreted as a physical scaling dimension.
Thus the first correction does not give a controlled quantitative improvement at the physical point.
As the large $N_b$ expansion is by nature asymptotic, it is plausible that the leading order term is already the optimal approximation for $N_b=1$.

However, at $\kappa=2$, the fluctuation expansion shows the leading $\mathbb{Z}_2$-even GNO operator $(1,1)$ to be an unstable background, in the sense that the fluctuation kernel has a negative eigenvalue, signalling the background is not a local minimum of the gauge effective action.\footnote{
One can still study disorder operators defined by an unstable monopole background. 
However, the corresponding state under the state–operator correspondence will generally be a superposition of energy eigenstates, so the disorder operator decomposes into operators with different scaling dimensions rather than possessing a single well-defined scaling dimension.
}
We observe that the phenomenon of unstable GNO monopoles has already been observed in ordinary Yang-Mills theory \cite{brandt_npb_1979} and non-chiral gauge theories \cite{dyer_arxiv_2013} with fermionic matter.
The instability at $\kappa=2$ persists for all monopoles with charge $(q,q)$ for $q>\frac{1}{2}$.
The origin of this instability is the presence of an exceptional multiplet at
\begin{equation}
    j=|q_{+}-1|,
\end{equation}
for $|q_+|\geq1$, with degeneracy $2|q_+|-1$. At $q_+=1$ this harmonic is a purely spatial mode.
We do observe that the instability is softened with decreasing $\kappa$; in particular, around $\kappa\sim 0.4$, all $(q,q)$ monopoles become stable.

\subsection{Energy Splitting}
In recent work, it was demonstrated that to obtain agreement between monopole scaling dimensions in Chern-Simons QED$_3$ theories and known dualities, it is necessary to include subleading contributions and energy splitting between degenerate monopoles \cite{chester_arxiv_2026}, 
as the energy splitting for some monopoles can be comparable in magnitude to the first subleading correction for small $N$.

To calculate the energy splitting \cite{chester_jhep_2018,chester_arxiv_2026}, we must isolate the temperature dependent terms in the subleading $\mathcal{O}(N_b^{0})$ free energy, which arise from a trace over the matter modes in the thermal path integral. Then, we find the (oscillator) Hamiltonian whose trace recovers these exact terms.
This procedure can produce non-zero contributions at zero temperature because the thermal trace of the splitting Hamiltonian resums repeated insertions of the leading effective interaction, which would appear at progressively higher orders in the ordinary saddle-point expansion at fixed $\beta$. The resulting expansion need not be uniform in $\beta$, so taking the large-$N_b$ and zero-temperature limits in different orders can give different results.

We can generalize this procedure to the $SO(4)_{k,-k}$ CSH theory. By Gauss' law, $\xi_+$ and $\xi_-$ (defined below Eq.~\eqref{eq:alpha_saddle_sol}) are the number of $\Phi_+$ and $\Phi_-$ quanta respectively that the monopole must be dressed with on average across $N_b$ scalar fields and $d_{q_\pm}$ orbitals. Hence, the $(1/2,1/2)$ monopole comes with $\xi_-=|\kappa|$ quanta of $\Phi_-$ per flavor and orbital and $\xi_+=0$ quanta of $\Phi_+$ per flavor and orbital.

At next-to-leading order, only the uncharged sector $(\sigma,a_{\uparrow/\downarrow3,\mu})$ produces kernel contributions behind this mechanism. Such contributions require both propagators of the one-loop bubble to lie in a partially occupied level, while the charged gauge bosons always pair $\Phi_-$ with $\Phi_+$. The derivation in \cite{chester_arxiv_2026} uses only the form factors of the occupied level and the static, $\beta$-independent kernel, so it carries over directly with our kernel in place of theirs:

\begin{equation}
\resizebox{\linewidth}{!}{$\displaystyle
\begin{gathered}
F_{q,\text{full}}^{(1)}=F_q^{(1)}+F_{q,\beta}^{(1)},\\
F_{q,\beta}^{(1)}=\frac{1}{2\beta}\left[\log (2\pi N_b d_{q_-}\xi_-(1+\xi_-))+(d_{q_-}^2-1)\log\beta +\sum_{l=1}^{d_{q_-}-1}(2l+1)\log(\xi_-(1+\xi_-)C_{q_-,l}+\beta^{-1})\right].
    \label{eq:beta_dep_free_energy}
\end{gathered}
$}
\end{equation}

Similarly to the scalar QED$_3$ case, $C_{q_-,l}$ is defined in terms of the zero-frequency $\beta$-independent kernels. However, because $d_{q_-}=1$ for the $(1/2,1/2)$ monopole, the sum in \eqref{eq:beta_dep_free_energy} contains no terms and the second term is zero. The surviving first term is not a splitting: it is the Stirling approximation correction to $\beta^{-1}\log\binom{N_b+|k|-1}{|k|}$, the entropy of an exactly degenerate multiplet of $|k|$ quanta in a single orbital. Thus, the splitting Hamiltonian is zero for the $(1/2,1/2)$ monopole.

In fact, the lack of splitting due to interactions mediated by uncharged bosons can be explained by symmetry. If all charged interactions are discarded from the action, the $O(N_b)$ flavor symmetry is enlarged to $U(N_b)_+\times U(N_b)_-$, acting on $\Phi_+$ and $\Phi_-$ separately. For $q_l=q_r=q$ we have $q_-=0$, so the $2|k|q$ dressing quanta occupy a single orbital and the degenerate states form $\mathrm{Sym}^{2|k|q}(\mathbb C^{N_b})$, which is irreducible under $U(N_b)_-$. By Schur's lemma, interactions mediated by $\sigma$ and $a_{\uparrow/\downarrow3,\mu}$ can only shift the whole multiplet uniformly. Such a shift is state-independent and is already contained in the ordinary large-$N_b$ expansion. This argument therefore holds for all $q_l=q_r$.

As such, we find no energy splitting for our $(1/2,1/2)$ monopole to subleading order in the free energy expansion, although we expect there to exist some energy splitting based on charged interactions. 
Calculating this splitting requires higher-order work in our saddle-point expansion and is beyond the scope of this work.

A second subtlety concerns the stability of the spherical saddle. 
When the partially occupied level has $d>1$, the $\beta$-dependent free energy contains the terms $\log(\xi(1\pm\xi)C_{q,l}+\beta^{-1})$ with $l\ge1$; if any $C_{q,l}<0$ these become complex at large $\beta$, signalling an instability towards a non-spherical saddle.
This was found to occur in fermionic QED$_3$ \cite{chester_arxiv_2026} for $|\kappa|>1/2$ with a partially filled excited Landau level, while the scalar QED$_3$ saddles remain spherical. For our $(1/2,1/2)$ monopole the occupied $\Phi_-$ level has $d_{q_-}=1$, so no $C_{q_-,l}$ appears in \eqref{eq:beta_dep_free_energy} and this mechanism is absent. Independently, we have checked that the spherical saddle is stable at Gaussian order; we therefore expect the spherical saddle we have taken to describe the lowest scaling dimension monopole.

\section{Semi-analytics from a large-$k$ expansion}
\label{sec:largek}

There is an additional alternative limit which we consider, with large $k$ but fixed $N_b=1$. As $k\to\infty$, the gauge field becomes classical and decouples from the $O(4)$ Wilson-Fisher (WF) scalar $\phi$. Although the $O(4)$ WF theory is not analytically solvable (without employing techniques such as large-$N_b$), a large set of its conformal data has been numerically calculated in the literature, which can be leveraged to obtain a large-$k$ expansion for our monopole scaling dimensions. 

Consider a GNO monopole with $q_L=q_R\equiv q\sim O(1)$, again on the sphere $S^2$. To leading order, the effect of the CS term is to enforce the Cartan charge $Q\equiv Q_L=-Q_R=qk$. This corresponds to the scalar $\tilde{\phi}\equiv\phi_3+i\phi_4$ with effective total charge $2qk$. Notice that $\tilde{\phi}$ does not see the monopole background since it couples to the $H_L-H_R=T^{34}$ component, while the flux lives in the $H_L+H_R=-T^{12}$ component. We therefore expect the charged scalar to form a superfluid, and the standard large-charge expansion using a superfluid effective field theory (EFT) is applicable. Recall that to leading order as previously discussed in Section~\ref{sec:largeq}, the superfluid EFT predicts the large-charge scaling dimension to be
\begin{equation}
    \Delta(Q)=c_{3/2} Q^{3/2}+c_{1/2} \sqrt{Q}+O(1),
\end{equation}
where the leading term comes from the bulk superfluid energy density and the second term is the leading curvature correction. Crucially, gauge fluctuations only enter the $O(1)$ correction through the Casimir energy, and perturbative correction to $c_{3/2}$ and $c_{1/2}$ should scale as $1/k^2$, which affect results only at $O(1/\sqrt{Q})$. 
Therefore, the universal coefficients $c_{3/2}$ and $c_{1/2}$ should be the same as in a pure $O(4)$ WF theory, which have been computed in Monte Carlo simulations \cite{banerjee_prl_2019}: $c_{3/2}\approx 0.852$ and $c_{1/2}\approx 0.416$. For $q=1/2$, we have
\begin{equation}
\label{eq:largekresult}
    \Delta_{\frac{1}{2},\frac{1}{2}}(k)=0.301k^{3/2}+0.294k^{1/2}+O(1).
\end{equation}
In the case $k=2$, we have $\Delta_{\frac{1}{2},\frac{1}{2}}\approx1.267$ and for $k=1$ we have $\Delta_{\frac{1}{2},\frac{1}{2}}\approx 0.595$, both of which are close to the values from numerics, given by $1.22$ \cite{somoza_prx_2021} and $0.518$ \cite{elshowk_prd_2012}, respectively.

The agreement between Eq.~\eqref{eq:largekresult} and the numerical results for $k=1,2$ encourages predictions for other values of $k$~\cite{ji_prl_2026}. For $k=3$, the CSH theory describes a transition from a double Fibonacci topological order to a trivial state with broken global $\mathbb{Z}_2$ symmetry, and we have the estimate of the leading $\mathbb{Z}_2$-odd operator $\Delta_{\frac{1}{2},\frac{1}{2}}\approx2.07$. For $k=4$, the CSH theory describes a similar transition of an $S_3$ quantum double, where the global $\mathbb{Z}_2$ symmetry exchanges non-abelian charge and flux with quantum dimension $d=2$, we have the estimation $\Delta_{\frac{1}{2},\frac{1}{2}}\approx2.996$, very close to marginality. Whether the monopole is actually relevant or not requires either higher-order calculation or numerics, for example, by simulating the sign-free lattice model proposed in Ref.~\cite{LuWangVishwanath2026}. For $k>4$, the monopole becomes strongly irrelevant, and the CSH theory describes a critical point instead of multi-critical point, with emergent $\mathbb{Z}_2$ symmetry in the IR even if the symmetry is broken at the UV.

\section{Discussion}
\label{sec:discussion}
We now discuss the physical interpretation of the leading large-$N_b$ monopole dimensions in Table~\ref{tab:monopole_dimensions} together with the first subleading results in Eq.~\eqref{eq:first_order_result_main1}.
We denote by $\mathcal M$ the lowest monopole carrying nontrivial $\mathbb{Z}_2$ flux, corresponding to $q_{L}=q_R=1/2$. Since half-integer flux carries nontrivial $w_2$, this operator is odd under the $\mathbb{Z}_2$ flux symmetry, which is identified with the self-duality symmetry of the toric code. We also denote by $\tau$ the lightest $\mathbb{Z}_2$-even monopole operator.
To begin, we will address the $N_b=1$ estimates, using only the leading order contribution.

\subsection{$N_b=1$}
For $N_b=1$ and $\kappa=1$, the $SO(4)_{1,-1}$ CSH theory has been conjectured to be dual to the three-dimensional Ising CFT \cite{ji_prl_2026}.
Under the duality, the Ising spin $\sigma$ corresponds to the lightest $\mathbb{Z}_2$-odd monopole $\mathcal{M}$. 
At leading order, $\Delta_{\mathcal M}^{(0)}=0.657$; the number quoted below for comparison with the Ising CFT is the formal $N_b=1$ leading-order extrapolation,
\begin{equation}
\Delta_{\mathcal M}^{\rm LO}\simeq 0.657.
\end{equation}
This should be compared with the scaling dimension of the Ising spin operator $\sigma$ calculated with conformal bootstrap \cite{elshowk_prd_2012},
\begin{equation}
    \Delta_\sigma \simeq 0.518.
\end{equation}
The agreement is not quantitative, but the result is reasonably close given that the physical theory corresponds to $N_b=1$, far from the controlled large-$N_b$ limit.

The lowest $\mathbb{Z}_2$-even monopole in the same theory has the leading coefficient $\Delta_{\tau}^{(0)}=1.491$, corresponding to the formal $N_b=1$ leading-order value
\begin{equation}
\Delta_{\tau}^{\rm LO}\simeq 1.491 .
\end{equation}
This is close to the Ising energy operator dimension,
\begin{equation}
    \Delta_\epsilon \simeq 1.413.
\end{equation}
This comparison should be interpreted with more caution. In the Ising CFT, the leading $\mathbb{Z}_2$-even scalar is the thermal operator, while in the CSH description, the operator $\tau$ is a monopole operator rather than the elementary scalar mass deformation.
The numerical closeness may therefore be coincidental. Alternatively, it may indicate substantial operator mixing between monopole and non-monopole operators with the same quantum numbers, as is natural once one extrapolates away from the large-$N_b$ (and large $k$) regime.

For the physically relevant $SO(4)_{2,-2}$ theory, the leading coefficient of the monopole scaling dimension is
\begin{equation}
    \Delta_{\mathcal M}^{(0)}=1.400,
\end{equation}
close to the numerical estimate $\Delta\simeq1.22$ for the leading $\mathbb Z_2$-odd operator at the self-dual toric-code transition \cite{somoza_prx_2021}. 
Since $\mathcal M$ is the minimal monopole charged under the $\mathbb Z_2$ flux symmetry, it remains the natural continuum operator to compare with the lattice $\mathbb Z_2$-odd scalar.

At $\kappa=2$, the lowest $\mathbb Z_2$-even GNO monopole has leading coefficient $\Delta_\tau^{(0)}=3.388$, so the formal $N_b=1$ leading-order value is
\begin{equation}
    \Delta_\tau^{\rm LO}=3.388.
\end{equation}
This lies above the relevance threshold at leading order and is consistent with the expectation that the CSH theory for the self-dual transition is a non-fine-tuned quantum critical point.
More generally, this result provides a characteristic semiclassical energy scale for the integer-flux monopole sector. Although the $(1,1)$ background is unstable at large $N_b$, one may still consider the disorder operator defined by this configuration. 
Under the state–operator correspondence, such an insertion corresponds to a superposition of operators with different scaling dimensions. 
Its long-distance behavior is then governed by the lowest-dimensional operator with which it has nonzero overlap. Thus, while the saddle-point result does not necessarily represent the scaling dimension of a distinct conformal primary, it provides a useful benchmark for the energetic structure of monopole configurations and a comparison with the observed critical behavior.
It is also possible that the instability of the $(1,1)$ background is caused by strong mixing with the lowest dimension $\mathbb{Z}_2$ operator, the scalar mass.

We remark that the operator $\tau$ should not be identified with the monopole of charge $(q_L,q_R)=(1,0)$: the latter has a higher leading-order scaling dimension and is exchanged with $(0,1)$ under the physical time reversal $\mathcal T$.
However, assuming their stability, it is possible that at the critical point, the lightest $\mathbb{Z}_2$ operators are the $(1,0)\pm (0,1)$ monopoles, in which case their leading order scaling dimension $4.220$ supports that they are likely irrelevant.

Let us also comment on the implications for the stability of the self-dual critical point.
It is useful to phrase these results in terms of the relevance threshold. In a $(2+1)d$ CFT, a scalar perturbation by an operator $\mathcal O$ is relevant if $\Delta_{\mathcal O}<3$, marginal at $\Delta_{\mathcal O}=3$, and irrelevant if $\Delta_{\mathcal O}>3$.
At leading order, the monopole dimensions increase with $\kappa$, and the formal $N_b=1$ extrapolation places the leading $\mathbb Z_2$-odd monopole near the relevance threshold around $\kappa=4$, in which case the CSH should be stable even to $\mathbb{Z}_2$-breaking perturbations.  
In general, increasing the Chern-Simons level works to suppress monopole perturbations.

At leading order, the $SO(4)_{2,-2}$ result also places the lightest $\mathbb Z_2$-even GNO monopole above $\Delta=3$, which is consistent with the absence of an additional $\mathbb Z_2$-even tuning at the self-dual toric-code transition.  However, the first-order calculation and instability of the $(1,1)$ GNO operator demonstrates that this leading-order irrelevance should not be regarded as a controlled conclusion. 
A different perturbation scheme, saddle point, or an independent numerical determination is needed to decide how robustly $\Delta_\tau$ remains above three.

\subsection{Larger $N_b$ and further directions}
At larger $N_b$, it is less understood how this field theory behaves, and in particular, there are no numerical simulations of microscopic models that flow to this CSH fixed point.
However, we note that the CSH framework in general has been used to describe proliferation transitions of non-Abelian anyons \cite{lu_arxiv_2026,cheng_arxiv_2026,nameki_arxiv_2026,cordova_prd_2026} in topologically ordered states, and it is hopeful that in those condensed matter settings, one can probe this critical field theory at higher flavor number.

Our leading large-$N_b$ calculation gives nontrivial benchmarks for the proposed CSH dualities, including values close to the Ising and self-dual toric-code data after the formal $N_b=1$ extrapolation.
The explicit $\mathcal O(N_b^0)$ calculation for the minimal $\mathbb{Z}_2$-odd and -even monopoles at $\kappa=2$, however, also exposes an important limitation:
the expansion is not quantitatively well controlled when extrapolated to small $N_b$.
Consequently, extrapolations to $N_b=1$ should be interpreted with caution, though the numerical agreement observed at leading order is a useful benchmark and suggests that for low $N_b$, the optimal truncation of the large-$N_b$ expansion may be at leading order, $\mathcal{O}(N_b)$.

One particularly interesting case may be $N_b=2$ and $k=2$ (so $\kappa=1$), which describes the self-dual transition of a toric code enriched by a global $O(2)$ symmetry. In this topological order, both the $e$ and $m$ anyons carry global  $O(2)$ charge $Q=1/2$ (known as $eCmC$ toric code~\cite{WangSenthil2013}). 
The global $O(2)$ symmetry has a mixed 't Hooft anomaly with time-reversal, and has a Hall conductance $\sigma_{xy}=1$ (mod $2$) if realized purely in $(2+1)d$. 
In the Higgs phase, not only the $\mathbb{Z}_2$ self-duality symmetry is broken as for $N_b=1$, but the global $U(1)$ symmetry is also broken due to the Higgs condensate. 
The Chern-Simons term also attaches a global charge $Q=1$ on the $(\frac{1}{2},\frac{1}{2})$ monopole, so the monopole serves as the order parameter for both broken symmetries. Our leading order $O(N_b)$ calculation predicts $\Delta_{\frac{1}{2},\frac{1}{2}}\approx 1.314$. The setup is similar to the one studied in Ref.~\cite{dumitrescu_arxiv_2026}, but with the $U(1)_e\times U(1)_m$ symmetry reduced to a single diagonal $U(1)$. It may be interesting to find a lattice realization of this transition from the toric code to a ``duality-breaking'' superfluid and compare with our prediction.

We consider several natural extensions of this work.
A first technical direction is to extend the $\mathcal O(N_b^0)$ determinant away from $q_L=q_R$, where additional density-gauge mixings and gauge fluctuations become allowed,
and to determine whether reorganizations or resummations of the large-$N_b$ series improve the physical $N_b=1$ extrapolation.  Another pursuit is to nonperturbatively characterize the full monopole spectrum, including the global symmetry quantum numbers of monopole operators at general $N_b$.
This is important as bare monopole operators carry gauge charge that must be dressed by matter fields to form gauge-invariant local operators. For $N_b>1$, there is also a nontrivial global symmetry,
and it would be useful to analyze the ’t Hooft anomalies of this broader family of $SO(4)_{k,-k}$ CSH theories.
This would clarify which monopole operators are symmetry-allowed, in the context of both the continuum field theory and in cases where the CSH is emergent, such as from an ultraviolet lattice system (similar to what has been done in the context of QED$_3$ as in \cite{song_nat_2019,song_prx_2020,calvera_arxiv_2021,zhang_scipost_2025,zhang_scipost_2026,zhang_prb_2026,zhang_arxiv_2026}).
Such studies of the CSH's kinematics, paired with studies of dynamical data such as scaling dimensions as done in this work, would be insightful for constraining its infrared stability and potential phase transitions.

\section*{Acknowledgements}
We thank S. Chester, Z. Komargodski, M. Metlitski, and T. Senthil for useful discussions.
YZ was supported by the National Science Foundation Graduate Research Fellowship under Grant No. 214106. Research at Perimeter Institute is supported in part by the Government of Canada through the Department of Innovation, Science and Economic Development; and by the Province of Ontario through the Ministry of Colleges, Universities, Research Excellence and Security.
We acknowledge the use of AI tools, including Claude and ChatGPT, to aid in the reasoning on large-$k$ expansion, verifying calculations, and in manuscript writing and coding.
\appendix
\section{Lie Algebra Conventions}
\label{app:conventions}
In the above, we have defined a real scalar $\phi$ in the $SO(4)$ fundamental,
\begin{equation}
\phi(x) = 
\begin{pmatrix}
\phi_1(x) \\
\phi_2(x) \\
\phi_3(x) \\
\phi_4(x)
\end{pmatrix} \in \mathbb{R}^4,
\qquad
A_\mu(x) = A_\mu^{AB}(x) \, T^{AB},\qquad
A,B = 1,\dots,4,\quad A<B,
\end{equation}
with $SO(4)$ fundamental generators
\begin{equation}
\begin{aligned}
    \bigl(T^{AB}\bigr)_{CD}
       &=i(\delta^A_C\delta^B_D-\delta^A_D\delta^B_C),
       \qquad (T^{AB})^\dagger=T^{AB},\\
    \mathrm{Tr}_4(T^{AB}T^{CD})
       &=2(\delta^{AC}\delta^{BD}-\delta^{AD}\delta^{BC}).
\end{aligned}
\end{equation}
We can write
\begin{equation}
(D_\mu \phi)_A
=
\partial_\mu \phi_A
-i A_\mu^{CD}\, (T^{CD})_{AB} \, \phi_B .
\end{equation}
As usual, the field strength is 
\begin{equation}
F_{\mu\nu}
=
\partial_\mu A_\nu
-
\partial_\nu A_\mu
-i
[A_\mu, A_\nu] .
\end{equation}
Lastly, the Chern-Simons term has level $k$ ($-k$) for $SU(2)_L$ ($SU(2)_R$), where we have used the isomorphism $SO(4)=SU(2)_L\times SU(2)_R/\mathbb{Z}_2$.
To find the $SU(2)_{L/R}$ generators, we decompose the Lie algebra of $SO(4)$ into self-dual and anti-self-dual components, 
\begin{equation}
    J_{L/R}^i
=
\pm \frac{1}{2}T^{i4}
-
\frac{1}{4}\,\epsilon^{ijk} T^{jk},
\qquad i=1,2,3.
\end{equation}
Note these generators satisfy
\begin{equation}
    [J_{L/R}^i, J_{L/R}^j]
=i
\epsilon^{ijk}J_{L/R}^k,\quad \mathrm{Tr}_4(J_{L/R}^i J_{L/R}^j)
=\delta^{ij}.
\end{equation}
In particular, $J^3_{L/R}=H_{L,R}$ of Section~\ref{sec:CSH_theory}.
For the Chern–Simons normalization, it’s convenient to think in terms of the fundamental of each $\mathfrak{su}(2)$. Letting $t^a=\sigma^a/2$, with $\mathrm{Tr}_2(t^at^b)=\frac{1}{2}\delta^{ab}$, we have
\begin{equation}
    iCS[A]_{k,-k}=\int-\frac{ik}{4\pi}\mathrm{Tr}_2\left(A_L\wedge dA_L-\frac{2i}{3}A_L\wedge A_L\wedge A_L\right)+\frac{ik}{4\pi}(L\leftrightarrow R).
\end{equation}

\section{Subleading Order: Gaussian fluctuations}
\label{app:subleading}

In this appendix we give the details of the $\mathcal O(N_b^0)$ calculation summarized in Sec.~\ref{sec:first_order}. 
To begin, we recall
\begin{equation}
\begin{split}
    S_{\rm fluc}[a,\sigma]&=\frac12\int d^3x\,d^3y\sqrt{g_xg_y}\,
       \begin{pmatrix}a(x)&\sigma(x)\end{pmatrix}
       \mathcal M(x,y)
       \begin{pmatrix}a(y)\\\sigma(y)\end{pmatrix},\\
    \mathcal M(x,y)&=
       \begin{pmatrix}
       \mathcal K(x,y)&i\mathcal H(x,y)\\
       i\mathcal H^T(y,x)&\mathcal D(x,y)
       \end{pmatrix},
\end{split}
\end{equation}
where
\begin{align}
    \mathcal D(x,y)&=\langle J(x)J(y)\rangle_c,\\
    \mathcal H_{sa}^\mu(x,y)&=-\langle J_{sa}^\mu(x)J(y)\rangle_c,\\
    \mathcal K^{\mu\nu}_{sa;tb}(x,y)
       &=2\delta(x,y)g^{\mu\nu}        \left\langle\mathcal{V}_{sa;tb}\right\rangle
         -\langle J_{sa}^\mu(x)J_{tb}^\nu(y)\rangle_c
         +\mathcal K^{\mu\nu}_{sa;tb;\rm CS}(x,y).
\end{align}
In the above, we note that $\mu$ labels coordinate indices of the gauge field, $s/t$ labels the $L/R$ of the $SU(2)_{L/R}$ subgroup, and $a/b$ labels the root and Cartan directions.
Charge conservation under the unbroken \(U(1)_L\times U(1)_R\) implies that the only potentially nonvanishing components of the quadratic kernel are
\begin{equation}
    \mathcal D,\qquad
    \mathcal H_{s3}^{\mu},\qquad
    \mathcal K_{s3;t3}^{\mu\nu},\qquad
    \mathcal K_{s+;s+}^{\mu\nu},\qquad
    \mathcal K_{s-;s-}^{\mu\nu},
    \qquad s,t\in\{L,R\}.
    \label{eq:allowed_kernel_blocks}
\end{equation}
All other components vanish by Cartan-charge conservation.
Here, the $\pm$ root directions label $J^\pm_{\sigma}\sim J^1_{\sigma}\pm iJ^2_{\sigma}$.
\subsection{Gauge fixing and the Faddeev-Popov determinant}
\label{app:fp}
We impose the background field gauge,
\begin{equation}
    \ol D_\mu a^\mu=0,
    \label{eq:app_background_gauge}
\end{equation}
and insert the Faddeev-Popov identity
\begin{equation}
    1=\frac{\det{}'(-\ol D^2)}{V_{\mathbb{H}^{(\mathcal{A})}}}
       \int Dg\,\delta[\ol D_\mu a_g^\mu].
    \label{eq:app_fp_identity}
\end{equation}
The prime removes stabilizer zero modes, whose gauge volume is $V_{\mathbb{H}^{(\mathcal{A})}}$.  Since $\mathcal A_{s,\tau}=-i\alpha_s$, the operator $\ol D_\tau$ is not anti-Hermitian.  Consequently the gauge slice is not the Hermitian-orthogonal complement of the gauge orbit.
This is why unlike the non-Chern-Simons case \cite{dyer_arxiv_2013},
we must keep the full determinant in Eq.~\eqref{eq:app_fp_identity} and evaluate the delta-functional's Jacobian separately, rather than assigning one square root of the determinant to an orthogonal-slice measure.

To calculate the Faddeev-Popov determinant contribution to the free energy, we will rewrite $F_{\rm FP}[\mathcal{A}]$ as $-\beta^{-1}\log Z_{\rm FP}[\mathcal{A}]$, where $Z_{\rm FP}[\mathcal{A}]$ is the partition function for a scalar ghost field $c$ valued in $\mathfrak{so}(4)$,
\begin{equation}
    Z_{\rm FP}=\int D\bar c\,Dc\,
      \exp\left[-\int d^3x\sqrt g\,\bar c(-\ol D^2)c\right]
      =\det{}'(-\ol D^2),
    \qquad
    F_{\rm FP}=-\frac1\beta\log\det{}'(-\ol D^2).
    \label{eq:app_fp_free}
\end{equation}  
Writing the background gauge field as
\begin{equation} \mathcal{A}=\sum_{\sigma=L,R}\mathcal{A}_{\sigma3,\mu}J^3_{\sigma}=\sum_{\sigma=L,R}(-i\alpha_{\sigma}d\tau+q_\sigma(\pm1-\cos\theta)d\phi)J^3_{\sigma},
\end{equation}
where we label the Cartan and root directions as $J^i_{\sigma}$.
Under the saddle point monopole background, we will decompose the ghost fields into charged and neutral sectors (along the root and Cartan directions),

\begin{equation}
    c_{\sigma\pm}\equiv\frac{1}{\sqrt{2}}\left(c_{\sigma1}\pm i c_{\sigma2}\right),\quad c_{\sigma3},
\end{equation}
onto which the action of the Cartan is diagonal
\begin{equation}
    \left[J^3_{\sigma},c_{\sigma\pm}J^\mp_{\sigma}\right]=\mp c_{\sigma\pm}J^\mp_{\sigma}.
\end{equation}
On the neutral ghosts, $\ol{D}_{\mu} c_{\sigma3}=\del_{\mu}c_{\sigma3}$, so the Faddeev-Popov operator is simply the scalar Laplacian, while the charged ghosts behave like scalars in a monopole background

\begin{equation}
\ol{D}_{\mu} c_{\sigma\pm} = \left(\partial_{\mu} \pm i\mathcal{A}_{\sigma3,\mu}\right)c_{\sigma\pm},
\end{equation}
allowing us to rewrite the ghost action,
\begin{equation}
    S_{ghost}=\int d^3x\;\sqrt{g}\sum_{\sigma,\pm}\left[-\bar{c}_{\sigma\pm}\left(\partial_{\mu} \pm i\mathcal{A}_{\sigma3,\mu}\right)^2c_{\sigma\pm}-\bar{c}_{\sigma3}(\del_{\mu})^2c_{\sigma3}\right],
\end{equation}
from which we find
\begin{equation}
    Z_{\rm FP}=\prod_{\sigma}\det \left[-\del_{\mu}^2\right]
    \det\left[-(\del_{\mu}-i\mathcal{A}_{\sigma3,\mu})^2\right]
    \det\left[-(\del_{\mu}+i\mathcal{A}_{\sigma3,\mu})^2\right].
\end{equation}

The functional determinants can be calculated as earlier, by expanding the original ghost fields in terms of the spherical monopole harmonics,
from which we have
\begin{equation}
    \begin{split}
Z_{\rm FP}=&\prod_{\sigma}\prod_{\omega_n}\prod_{m=-l}^l \left(\prod_{l\ge 0}\left[\omega_n^2+l(l+1)\right]\right)\times\\  &\left(\prod_{l\ge q_{\sigma}}\left[(\omega_n-i\alpha_{\sigma})^2+\lambda_{l,q_{\sigma}}^2\right]
    \left[(\omega_n+i\alpha_{\sigma})^2+\lambda_{l,q_{\sigma}}^2\right]\right).
    \end{split}
\end{equation}
We have denoted $\lambda_{l,q}=\sqrt{l(l+1)-q^2}$ to be the eigenvalues of the Laplacian on the sphere.
The Faddeev-Popov determinant contribution to the free energy is then
\begin{equation}
\begin{split}
        F_{\rm{FP}}[\mathcal{A}]&=-\beta^{-1}\sum_{\sigma}\sum_{n\in\mathbb{Z}}\left(\sum_{l\geq 0}d_l
        \log\left[\omega_n^2+l(l+1)\right]\right.\\
&+\left.\sum_{l\geq q_\sigma}
d_l\Big(\log\left[(\omega_n-i\alpha_\sigma)^2+l(l+1)-q_\sigma^2\right]+\log\left[(\omega_n+i\alpha_\sigma)^2+l(l+1)-q_\sigma^2\right]\Big) \right)
\\
&=-\beta^{-1}\sum_{\sigma}
    \left(\sum_{l\geq 0}d_{l}\log\left[2\cosh\left(\beta \lambda_{l,0}\right)-2\right]\right.\\
&\qquad+2\left.\sum_{l\geq q_\sigma}d_l \log\left[2(\cosh(\beta \lambda_{l,q_{\sigma}})-\cosh(\beta\alpha_{\sigma}))\right]\right).\end{split}
\end{equation}
Imposing the gauge condition of Eq.~\eqref{eq:gauge_fix_background_field} contributes an additional Jacobian factor per gauge field mode, which we evaluate along with the Faddeev-Popov determinant contribution before any regularization is done.
\subsection{Harmonic decomposition and Ward identities}

Like we did for the ghosts, we fix the root labels for the gauge field in the same convention,
\begin{equation}
    J^\pm_{s}=\frac{J^1_{s}\pm iJ^2_{s}}{\sqrt2},\qquad
    a_{s\pm}=\frac{a_{s1}\pm ia_{s2}}{\sqrt2},\qquad
    c_{s\pm}=\frac{c_{s1}\pm ic_{s2}}{\sqrt2}.
    \label{eq:app_root_labels}
\end{equation}
Then $a_{s1}J^1_{s}+a_{s2}J^2_{s}=a_{s+}J^-_{s}+a_{s-}J^+_{s}$: the coefficient labeled $+$ has adjoint charge $-1$.
The background preserves $U(1)_L\times U(1)_R$, separating the neutral sector $(\sigma,a_{L3},a_{R3})$ from the two root pairs. 
In the neutral sector we will decompose the gauge field into spherical vector harmonics
\begin{equation}
    \mathcal{X}_{a,jm}=\frac{\vec{D}_aY_{jm}}{\sqrt{j(j+1)}},\qquad
    \mathcal{Y}_{a,jm}=\frac{\epsilon_a{}^b\vec{D}_bY_{jm}}{\sqrt{j(j+1)}},
    \qquad j\ge1,
\end{equation}
which we denote the $E$ and $B$ modes, respectively.
In the ordered basis $(B,\tau,E)$, the background gauge condition and the corresponding projection onto the orthogonal space read
\begin{equation}
    -i\omega_na_{3\tau}-\sqrt{j(j+1)}\,a_{3E}=0,
    \qquad
    \begin{pmatrix}a_{3B}\\a_{3\tau}\\a_{3E}\end{pmatrix}
    =P_0\begin{pmatrix}a_{3B}\\a_{3\tau}\end{pmatrix},
    \quad
    P_0=\begin{pmatrix}1&0\\0&1\\0&-i\omega_n/\sqrt{j(j+1)}\end{pmatrix}.
    \label{eq:app_P0}
\end{equation}
The neutral gauge kernel has right null vector $(0,i\omega_n,-\sqrt{j(j+1)})^T$ and left null row $(0,-i\omega_n,-\sqrt{j(j+1)})$, so it is important when taking the free energy we do not include these zero eigenvalues of the kernel. These Ward identities determine its $E$ rows and columns from its $(B,\tau)$ entries. From here on, we will also define
$\Omega_{s,n}\equiv \omega_n+i\alpha_s$.

For the charged angular components, we will use the vector monopole spherical harmonics \cite{weinberg_prd_1994}
\begin{equation}
    \vec{C}^\lambda_{a;qjm}=(D_a-i\lambda\epsilon_a{}^bD_b)Y_{qjm},
    \qquad \vec{D}_a=\partial_a-i\mathcal A_a,
    \qquad \lambda=\pm1,
    \label{eq:app_C_def}
\end{equation}
where in this equation $\mathcal{A}=q(\pm1-\cos\theta)d\phi$ is the charge-$q$ Dirac monopole configuration.
We will make heavy use of the identities
\begin{align}
    \vec{C}^\lambda_\phi&=i\lambda \vec{C}^\lambda_\theta,
    &&\vec{D}^a\vec{C}^\lambda_{a;qjm}=-\varepsilon_\lambda(j,q)^2Y_{qjm},\\
    \varepsilon_\lambda(j,q)&\equiv-\lambda\sqrt{j(j+1)-q(q-\lambda)},
    && \quad n_\lambda^2=2\varepsilon_\lambda(j,q)^2,\\
    \sum_m|\vec{C}^\lambda_{qjm}(\Omega)|^2
       &=n_\lambda^2\frac{2j+1}{4\pi},
    &&\int d\Omega\,\vec{C}^{+*}_{qjm}\cdot \vec{C}^-_{qjm}=0.
    \label{eq:app_C_identities}
\end{align}
Equivalently, the unit-normalized divergence magnitudes are $\ell_{j;q,\lambda}^2\equiv\varepsilon_\lambda^2/2$, so that
\begin{equation}
    \ell_+^2+\ell_-^2=j(j+1)-q^2,\qquad
    \ell_+^2-\ell_-^2=q.
    \label{eq:app_ell_identity}
\end{equation}
At $j=q>0$, $\vec{C}^-_{q,q,m}$ vanishes identically, while at the minimal charge $q=1/2$ there is therefore just one spatial harmonic at the lowest $j$.
Lastly, the temporal component of the gauge field is expanded in $\hat{\tau}Y_{qjm}$.
While this can be labeled by $\lambda=0$, we will proceed by assuming $\lambda =\pm1$.
The $\tau$ components of the $a_{s\pm}$'s can then be obtained by the application of the Ward identities.
In this coefficient basis for $(a_{s+,\tau},a_{s+,+},a_{s+,-})$, the charged gauge condition is
\begin{equation}
    -i\Omega_{s,n}a_{s+\tau}
      -\varepsilon_+^2a_{s+,+}-\varepsilon_-^2a_{s+,-}=0,
    \label{eq:app_charged_gauge}
\end{equation}
where $\varepsilon_\pm\equiv\varepsilon_\pm(j,-q_s)$.
For $\Omega_{s,n}\ne0$ it is solved by $a=P_sa_{\vec{\lambda}}$
\begin{equation}
P_s=\begin{pmatrix}i\varepsilon_+^2/\Omega_{s,n}&i\varepsilon_-^2/\Omega_{s,n}\\1&0\\0&1\end{pmatrix}
    \label{eq:app_Ps}.
\end{equation}

\subsection{Scalar Green's functions and harmonic projection}
In the simultaneous weight basis of $J^3_{L},J^3_{R}$, let $s_L,s_R=\pm1$ and define
\begin{equation}
    \widetilde q=\frac{s_Lq_L+s_Rq_R}{2},\qquad
    \widetilde\alpha=\frac{s_L\alpha_L+s_R\alpha_R}{2},
\end{equation}
so the spectrum is given by $E_{j,\widetilde q}=\sqrt{(j+\tfrac12)^2-\widetilde q^2+\mu}$.
For computations, it will be useful to define the weight fields as unitary linear combinations of the fields $\Phi_{\pm}$ defined previously in Eq.~\eqref{eq:Phi_pm_initial}.
The relation between the two complex scalar fields used in the leading-order
calculation and the simultaneous $J^3_{L},J^3_{R}$ weight basis used for the
Green's functions is
\begin{center}
\begin{tabular}{c|c|c|c}
field & $(s_L,s_R)$
& $(\widetilde q,\widetilde\alpha)$
& Green's function \\ \hline
$\Phi_+/\sqrt2$ & $(+,+)$
& $(q_+,\alpha_+)$
& $G_{++}(x,x')
   =\tfrac12\langle\Phi_+(x)\Phi_+^*(x')\rangle$ \\[1mm]

$\Phi_+^*/\sqrt2$ & $(-,-)$
& $(-q_+,-\alpha_+)$
& $G_{--}(x,x')
   =\tfrac12\langle\Phi_+^*(x)\Phi_+(x')\rangle$ \\[1mm]

$\Phi_-/\sqrt2$ & $(+,-)$
& $(q_-,\alpha_-)$
& $G_{+-}(x,x')
   =\tfrac12\langle\Phi_-(x)\Phi_-^*(x')\rangle$ \\[1mm]

$\Phi_-^*/\sqrt2$ & $(-,+)$
& $(-q_-,-\alpha_-)$
& $G_{-+}(x,x')
   =\tfrac12\langle\Phi_-^*(x)\Phi_-(x')\rangle$
\end{tabular}
\end{center}

Consequently,
\begin{equation}
    G_{--}(x,x')=G_{++}(x',x),
    \qquad
    G_{-+}(x,x')=G_{+-}(x',x).
\end{equation}
We find
\begin{equation}
    G_{s_Ls_R}(x,x')=\frac1{2\beta}\sum_{n\in\mathbb Z}
       \sum_{j\ge|\widetilde q|}\sum_{m=-j}^j
       \frac{e^{-i\omega_n(\tau-\tau')}
       Y_{\widetilde qjm}(\Omega)Y^*_{\widetilde qjm}(\Omega')}
       {(\omega_n-i\widetilde\alpha)^2+E_{j,\widetilde q}^2}.
    \label{eq:app_green_spectral}
\end{equation}
Using the scalar monopole spherical harmonic addition formulas
\begin{equation}
    \sum_mY_{qjm}(\Omega)Y^*_{qjm}(\Omega')
       =e^{-2iq\Theta(x,x')}F_{q,j}(\gamma),\qquad
    F_{-q,j}=F_{q,j},\quad F_{0,j}(\theta)=\frac{d_j}{4\pi}P_j(\cos\theta),
    \label{eq:app_addition_theorem_explicit}
\end{equation}
and for $0\le\Delta\tau=\tau-\tau'\pmod\beta<\beta$, defining
\begin{equation}
    f(\Delta\tau;\alpha,E)
      =\frac{e^{(\alpha-E)\Delta\tau}}{1-e^{-\beta(E-\alpha)}}
       +\frac{e^{(\alpha+E)(\Delta\tau-\beta)}}{1-e^{-\beta(E+\alpha)}},
    \label{eq:app_f_definition}
\end{equation}
we obtain the expression
\begin{equation}
    G_{s_Ls_R}(x,x')=
       \sum_{j\ge|\widetilde q|}
       \frac{e^{-2i\widetilde q\Theta(x,x')}F_{\widetilde q,j}(\gamma)}
       {4E_{j,\widetilde q}}\,
       f(\Delta\tau;\widetilde\alpha,E_{j,\widetilde q}).
    \label{eq:app_green_position}
\end{equation}
Now, expanding the fluctuations in the vector and scalar monopole spherical harmonics, we can diagonalize the fluctuation kernel, which is rotationally invariant along $S^2$ and translationally invariant along ${S}^1_{\beta}$.
For instance, expanding the neutral modes (the gauge field is instead expanded in the ordinary vector spherical harmonic basis)
\begin{align}
    \sigma&=\frac{1}{\sqrt{\beta}}\sum_n\sum_{j,m}\mathfrak{s}^j(\omega_n)e^{-i\omega_n\tau}Y_{jm},
\end{align}
the density kernel is
\begin{equation}
    \mathcal D(x,x')=2N_b\sum_{s_L,s_R}
       G_{s_Ls_R}(x,x')G_{-s_L,-s_R}(x,x'),
\end{equation}
which can be expanded in the basis of the field coefficients, schematically giving $\sigma\mathcal{D}\sigma\sim\sum_{n,j,m} (\mathfrak{s}^j(\omega_n))^{\dagger}\vec{\mathcal{D}}_{j}(\omega_n)\mathfrak{s}^{j}(\omega_n)$.
We observe that rotational invariance constrains the kernel components $\vec{\mathcal{D}}$ to be independent of $m$.
This leads us to the expression for the kernel matrix elements
\begin{equation}
  \vec{\mathcal{D}}_j(\omega_n)=\frac{4\pi}{2j+1}
      \int d^3x\,e^{i\omega_n\tau}
      \lim_{x'\to0}\sum_mY_{jm}(\Omega)\mathcal D(x,x')Y^*_{jm}(\Omega')
    \label{eq:app_D_projection}
\end{equation}
for the scalar sector 
and for the mixed gauge-scalar sector elements
\begin{equation}
\vec{\mathcal{H}}_{sa,j}^{\mathcal{Z}}(\omega_n)=\frac{4\pi}{2j+1}
      \int d^3x\,e^{i\omega_n\tau}
      \lim_{x'\to0}\sum_m \mathcal{Z}_{jm,\mu}^*(\Omega)\mathcal{H}_{sa}^{\mu}(x,x')Y_{jm}(\Omega'),
    \label{eq:app_H_projection}
\end{equation}
where $\mathcal{Z}$ labels the ordinary vector spherical harmonics ($\mathcal{X}$, $\mathcal{Y}$, and $Y\hat{\tau}$).
An element of the root sector gauge fluctuation kernel, in the monopole vector harmonic basis specified above, is
\begin{equation}
\begin{gathered}
    \vec{\mathcal{K}}_{(s+),j}^{\lambda\lambda'}(\omega_n)
      =\frac{4\pi}{2j+1}\int d^3x\,e^{i\omega_n\tau}
       \lim_{x'\to0}\sum_m \vec{C}^{\lambda*}_{\mu;(-q_s)jm}(\Omega)
       \mathcal K_{(s+)}^{\mu\nu}(x,x')\vec{C}^{\lambda'}_{\nu;(-q_s)jm}(\Omega').
\end{gathered}
    \label{eq:app_charged_projection}
\end{equation}
We have slightly suppressed notation in the above, writing $\mathcal{K}_{sa;sa}^{\bullet}$ in $\mathcal{M}$ as ${\mathcal{K}}_{(sa)}^{\bullet}$ in the charged sector.
The $(s-)$ block is the complex conjugate of the $(s+)$ block, and the two enter $\Delta^{(1)}$ together through $2\,{\rm Re}\log$.
In the above, we have averaged over $m$ and used rotational symmetry to place the second point at the
north pole of the spatial sphere. Furthermore, as the kernel coefficients depend only on $\tau-\tau'$, their Fourier transforms are diagonal in frequency.

The explicit expressions for the matrix elements are cumbersome and involve many terms, so we do not reproduce them in full. Instead, we highlight the main ingredients of their derivation, together with the simplifications and consistency checks that are important for the numerical evaluation.
First, in deriving the expressions for 
\begin{equation}\lim_{x' \to 0}\sum_{m = -j}^j {\vec{C}}^{\lambda*}_{a;qjm}(\theta, \phi) {\vec C}_{a';qjm}^{\lambda'}(\theta', \phi'),
\end{equation}
we use the property of scalar monopole harmonics
\begin{equation}
    \sum_{m=-j}^jY_{qjm}^*(\theta,\phi)Y_{qjm}(\theta',\phi')=\left(e^{-i2q\Theta}F_{qj}(\gamma)\right)^*.
\end{equation}
The function $F$ and relative angles $\gamma,\Theta$ are defined through
\begin{align}
    F_{ql}(\gamma)&=\sqrt{
    \frac{2l+1}{4\pi}
    }Y_{ql(-q)}(\gamma,0),\\
    e^{i\Theta}\cos\left(\frac{\gamma}{2}\right)&=\cos\left(\frac{\theta}{2}\right)\cos\left(\frac{\theta'}{2}\right)+e^{-i(\phi-\phi')}\sin\left(\frac{\theta}{2}\right)\sin\left(\frac{\theta'}{2}\right).
\end{align}
As such, we can find
\begin{align}
    &\lim_{x' \to 0}\sum_{m = -j}^j {\vec{C}}^{\lambda*}_{a;qjm}(\theta, \phi) {\vec C}_{a';qjm}^{\lambda'}(\theta', \phi')\\
    &=\lim_{x'\rightarrow0}\left(\vec{D}_{\mathcal{A}_\sigma a}^*+\lambda i{\epsilon_a}^b\vec{D}_{\mathcal{A}_\sigma b}^*\right)\left(\vec{D}_{\mathcal{A}_\sigma a'}-\lambda' i{\epsilon_{a'}}^{b'}\vec{D}_{\mathcal{A}_\sigma b'}\right)e^{i2q\Theta}F_{qj}(\gamma)\\
    &=\resizebox{0.85\linewidth}{!}{$\displaystyle
     \begin{pmatrix}
        1&{i\lambda}\\
        {-i\lambda}&1
    \end{pmatrix}
    \begin{pmatrix}
            -F''_{ qj}(\theta) & \frac{i q(F_{ qj}(\theta)+\sin\theta F'_{ qj}(\theta))}{1+\cos\theta}\\
            \frac{-i q(F_{ qj}(\theta)+\sin\theta F'_{ qj}(\theta))}{1+\cos\theta} & -\frac{F'_{ qj}(\theta)}{\sin\theta}{-}q^2\tan^2\frac{\theta}{2}F_{ qj}(\theta)
        \end{pmatrix}
        \begin{pmatrix}
            1&{i\lambda'}\\
            {-i\lambda'}&1
        \end{pmatrix}
        \begin{pmatrix}
            \cos\phi & \sin\phi\\
            -\sin\phi & \cos\phi
        \end{pmatrix}.$},
\end{align}
where we have used the notation $\vec{D}_{\mathcal{A},a}\equiv\partial_a-i\mathcal{A}_a$.

Additionally, we examine the form of the temporal integrals in the infinite $\beta$ limit.
In addition to $f$,
we will introduce
\begin{equation}
    \widehat g(\tau;\alpha,E)
      =\frac{e^{(\alpha-E)\tau}}{1-e^{-\beta(E-\alpha)}}
       -\frac{e^{(\alpha+E)(\tau-\beta)}}{1-e^{-\beta(E+\alpha)}},
    \qquad (\partial_\tau-\alpha)f=-E\widehat g.
\end{equation}
In all of the elements, there is a Euclidean time integral over one of the two products
\begin{align}
    I_\tau(\alpha_1,\alpha_2,E_1,E_2)
       &=\int_0^\beta d\tau\,e^{i\omega_n\tau}f_1(\tau)f_2(\tau),\\
    K_g(\alpha_1,\alpha_2,E_1,E_2)
       &=\int_0^\beta d\tau\,e^{i\omega_n\tau}\widehat g_1(\tau)\widehat g_2(\tau).
    \label{eq:app_temporal_integrals}
\end{align}
When both internal modes have vanishing occupation, the large-$\beta$ limit gives
\begin{equation}
    I_\tau^{\rm bulk}=K_g^{\rm bulk}
       =\frac1{\Lambda-i\Omega}+\frac1{\Lambda+i\Omega}
       =\frac{2\Lambda}{\Lambda^2+\Omega^2},
    \quad \Lambda=E_1+E_2,\quad
    \Omega=\omega_n-i(\alpha_1+\alpha_2),
    \label{eq:app_Itau}
\end{equation}
where $\Omega=\omega_n$ for a neutral bubble and $\Omega=\Omega_{L,n}$ for the charged $L$ bubble with $(\alpha_1,\alpha_2)=(-\alpha_+,-\alpha_-)$.

The lowest zero-flux mode is different.  From Eq.~\eqref{eq:alpha_saddle_sol},
\begin{equation}
    \lim_{\beta\to\infty}
    \frac1{e^{\beta(E_{q_i,q_i}-|\alpha_i|)}-1}=\xi_i,
    \qquad \xi_+=0,\quad \xi_-=2\kappa q_+\quad(q_L=q_R).
    \label{eq:app_marginal_occupation}
\end{equation}
This finite occupation produces an additional, nondecaying contribution. For a bubble with such a ``marginal'' leg satisfying this condition, its extra contribution is
\begin{equation}
    \delta I_\tau=
      \xi_1\frac{2E_2}{E_2^2+\Omega_2^2}
      +\xi_2\frac{2E_1}{E_1^2+\Omega_1^2},
    \qquad \Omega_i=\omega_n-i\alpha_i,
    \label{eq:app_condensate}
\end{equation}
where $\xi_i$ is zero unless leg $i$ is the occupied lowest mode.  The derivative integral must be retained separately. 
For such a leg of holonomy $\alpha_{\rm marg}$, its contribution, in the same convention, is
\begin{equation}
    \delta K_g=s\,\xi\frac{-2i\Omega}{E^2+\Omega^2},
    \qquad s=-\sgn(\alpha_{\rm marg}),
    \label{eq:app_condensate_derivative}
\end{equation}
where $E$ and $\Omega$ refer to the other leg.

Finally, we observe that at $q_L=q_R$, we have an additional parity symmetry of the theory.
This global symmetry consists of a spatial reflection combined with the internal reflection $\phi_{b,1}\rightarrow-\phi_{b,1}$ of Section~\ref{sec:CSH_theory}, which exchanges $SU(2)_L\leftrightarrow SU(2)_R$ and reverses the Cartan generators, $H_L\leftrightarrow-H_R$. At $q_L=q_R$ it maps the monopole background, including its holonomy, to itself.
In the neutral combinations
\begin{equation}
    \label{eq:updown_rootbasis}
    a_{\uparrow/\downarrow3,\mu}=\frac{a_{L3,\mu}\pm a_{R3,\mu}}{\sqrt2},
\end{equation}
its even and odd components are
\begin{equation}
    \text{even}:\ (\sigma,B_{\uparrow},\tau_{\downarrow},E_{\downarrow}),
    \qquad
    \text{odd}:\ (\tau_{\uparrow},E_{\uparrow},B_{\downarrow}).
    \label{eq:app_parity_table}
\end{equation}
It follows that
\begin{equation}
    \vec{\mathcal{H}}_{\uparrow3}^\tau=\vec{\mathcal{H}}_{\downarrow3}^B=0,\qquad
\vec{\mathcal{K}}_{\uparrow3;\downarrow3}^{BB}=\vec{\mathcal{K}}_{\uparrow3;\downarrow3}^{\tau\tau}=
\vec{\mathcal{K}}_{\uparrow3;\uparrow3}^{\tau B}=\vec{\mathcal{K}}_{\downarrow3;\downarrow3}^{\tau B}=0.
    \label{eq:app_parity_zeros}
\end{equation}
The remaining mixed kernels $\mathcal H_{\uparrow3}^B$ and $\mathcal H_{\downarrow3}^\tau$ are generally nonzero even at $q_-=\alpha_+=0$.  The first comes from the flux-carrying scalar sector and the second from the occupied zero-flux sector.
Combined with the constraints in Eq.~\eqref{eq:allowed_kernel_blocks} and the Ward identities, we obtain the full form of the matrix elements.
For a fixed external mode $(\omega_n,j,m)$, it is useful to order the
fluctuations as
\begin{equation}
\begin{split}
\Psi_{njm}=\big(
&\sigma;\,
a_{L3}^{B},a_{L3}^{\tau},a_{L3}^{E};\,
a_{R3}^{B},a_{R3}^{\tau},a_{R3}^{E};\\
& a_{L+}^{\tau},a_{L+}^{+},a_{L+}^{-};\,
a_{L-}^{\tau},a_{L-}^{+},a_{L-}^{-};\,
a_{R+}^{\tau},a_{R+}^{+},a_{R+}^{-};\,
a_{R-}^{\tau},a_{R-}^{+},a_{R-}^{-}
\big)^T .
\label{eq:full_fluctuation_basis}
\end{split}
\end{equation}
Thus, before imposing the background-gauge constraint, the Hessian is a
$19\times19$ matrix for each angular momentum mode.  Charge conservation under the unbroken
$U(1)_L\times U(1)_R$ (no charged $L$-$R$ mixing and no charged
$\sigma$-gauge mixing) gives the block structure
\begin{equation}
\resizebox{0.9\linewidth}{!}{$\displaystyle
\vec{\mathcal M}_j(\omega_n)=
\begin{pmatrix}
\vec{\mathcal D}_j(\omega_n)
&
i\vec{\mathcal H}_{L,j}^{T}(-\omega_n)
&
i\vec{\mathcal H}_{R,j}^{T}(-\omega_n)
&
0&0&0&0
\\
i\vec{\mathcal H}_{L,j}(\omega_n)
&
\vec{\mathcal K}_{L3;L3,j}(\omega_n)
&
\vec{\mathcal K}_{L3;R3,j}(\omega_n)
&
0&0&0&0
\\
i\vec{\mathcal H}_{R,j}(\omega_n)
&
\vec{\mathcal K}_{R3;L3,j}(\omega_n)
&
\vec{\mathcal K}_{R3;R3,j}(\omega_n)
&
0&0&0&0
\\
0&0&0
&
0
&
\vec{\mathcal C}_{L,j}(\omega_n)
&
0&0
\\
0&0&0
&
\vec{\mathcal C}_{L,j}^{T}(-\omega_n)
&
0
&
0&0
\\
0&0&0
&
0&0
&
0
&
\vec{\mathcal C}_{R,j}(\omega_n)
\\
0&0&0
&
0&0
&
\vec{\mathcal C}_{R,j}^{T}(-\omega_n)
&
0
\end{pmatrix}.$}
\label{eq:full_19_fluctuation_matrix}
\end{equation}
Here each neutral gauge block is a $3\times3$ matrix in the ordered
basis $(B,\tau,E)$ and using gauge invariance, we have
\begin{equation}
\vec{\mathcal K}_{s3;t3,j}(\omega_n)
=
\begin{pmatrix}
\vec{\mathcal K}_{s3;t3,j}^{BB}
&
\vec{\mathcal K}_{s3;t3,j}^{B\tau}
&
\dfrac{i\omega_n}{\sqrt{j(j+1)}}
 \vec{\mathcal K}_{s3;t3,j}^{B\tau}
\\
\vec{\mathcal K}_{s3;t3,j}^{\tau B}
&
\vec{\mathcal K}_{s3;t3,j}^{\tau\tau}
&
\dfrac{i\omega_n}{\sqrt{j(j+1)}}
 \vec{\mathcal K}_{s3;t3,j}^{\tau\tau}
\\
-\dfrac{i\omega_n}{\sqrt{j(j+1)}}
 \vec{\mathcal K}_{s3;t3,j}^{\tau B}
&
-\dfrac{i\omega_n}{\sqrt{j(j+1)}}
 \vec{\mathcal K}_{s3;t3,j}^{\tau\tau}
&
\dfrac{\omega_n^2}{\sqrt{j(j+1)}^2}
 \vec{\mathcal K}_{s3;t3,j}^{\tau\tau}
\end{pmatrix}
\label{eq:neutral_K_full}
\end{equation}
with $s,t=L,R$.  These relations follow from the right and left Ward
identities
\begin{equation}
\vec{\mathcal K}_{s3;t3,j}(\omega_n)
\begin{pmatrix}0\\ i\omega_n\\-\sqrt{j(j+1)}\end{pmatrix}=0,
\qquad
\begin{pmatrix}0&-i\omega_n&-\sqrt{j(j+1)}\end{pmatrix}
\vec{\mathcal K}_{s3;t3,j}(\omega_n)=0.
\label{eq:neutral_K_Ward}
\end{equation}
Consequently only the $(B,\tau)\times(B,\tau)$ entries of each neutral
gauge block are independent.

Similarly, the gauge-first mixed kernel can be written
\begin{equation}
\vec{\mathcal H}_{s,j}(\omega_n)
=
\begin{pmatrix}
\vec{\mathcal H}_{s3,j}^{B}(\omega_n)\\
\vec{\mathcal H}_{s3,j}^{\tau}(\omega_n)\\
-\dfrac{i\omega_n}{\sqrt{j(j+1)}}
 \vec{\mathcal H}_{s3,j}^{\tau}(\omega_n)
\end{pmatrix}
\label{eq:neutral_H_full}
\end{equation}
while the scalar-to-gauge row is
$i\vec{\mathcal H}_{s,j}^{T}(-\omega_n)$, as required by
$\vec{\mathcal M}(\omega_n)
 =\vec{\mathcal M}^{T}(-\omega_n)$.

For each charged root pair, $\vec{\mathcal C}_{s,j}$ is the
$3\times3$ charged block in the ordered basis $(\tau,+,-)$. 
Gauge invariance constrains the full charged Hessian to be
\begin{equation}
\vec{\mathcal C}_{s,j}(\omega_n)
=
\begin{pmatrix}
\dfrac{
 \vec{\mathcal K}_{(s),j}^{++}
+\vec{\mathcal K}_{(s),j}^{+-}
+\vec{\mathcal K}_{(s),j}^{-+}
+\vec{\mathcal K}_{(s),j}^{--}}
{4\Omega_{s,n}^{\,2}}
&
\dfrac{i\left(
 \vec{\mathcal K}_{(s),j}^{++}
+\vec{\mathcal K}_{(s),j}^{-+}\right)}
{2\Omega_{s,n}}
&
\dfrac{i\left(
 \vec{\mathcal K}_{(s),j}^{+-}
+\vec{\mathcal K}_{(s),j}^{--}\right)}
{2\Omega_{s,n}}
\\
-\dfrac{i\left(
 \vec{\mathcal K}_{(s),j}^{++}
+\vec{\mathcal K}_{(s),j}^{+-}\right)}
{2\Omega_{s,n}}
&
\vec{\mathcal K}_{(s),j}^{++}
&
\vec{\mathcal K}_{(s),j}^{+-}
\\
-\dfrac{i\left(
 \vec{\mathcal K}_{(s),j}^{-+}
+\vec{\mathcal K}_{(s),j}^{--}\right)}
{2\Omega_{s,n}}
&
\vec{\mathcal K}_{(s),j}^{-+}
&
\vec{\mathcal K}_{(s),j}^{--}
\end{pmatrix},
\label{eq:charged_full_block}
\end{equation}
where
$\Omega_{s,n}=\omega_n+i\alpha_s$, as defined earlier.

\paragraph{The neutral sector.}
All of the integrals appearing in the calculation of the neutral sector matrix components are of the triple overlap type, similar to the form below (and as derived in \cite{dyer_jhep_2015})
\begin{equation}
    I_D(j,j',j'';q)=\int_0^\pi d\theta\sin\theta\,
       F_{0,j}(\theta)F_{q,j'}(\theta)F_{q,j''}(\theta).
\end{equation}
$I_D$ can be evaluated using Wigner $3j$ symbols to be
\begin{equation}
\left(
\frac{(2j+1)(2j'+1)(2j''+1)}{32\pi^3}\right)
{\begin{pmatrix}
j& j' & j'' \\
0 & -q & q
\end{pmatrix}}^2.
\end{equation}
The result for one component of the gauge kernel takes the form
\begin{equation}
    \vec{\mathcal{K}}_{(\uparrow/\downarrow)33,j}^{\tau\tau}(\omega_n)
       =\frac{4\pi}{2j+1}(2\pi)\frac{N_b}{2}
        \sum_{s_Ls_R=\pm1}\sum_{j',j''} I_D(j,j',j'';\widetilde q)
        \frac{(E_{j'}^2+E_{j''}^2)I_\tau
                    -2E_{j'}E_{j''}K_g}{8E_{j'}E_{j''}},
    \label{eq:app_neutral_tautau_simplified}
\end{equation}
where the $\uparrow/\downarrow$ basis for the Cartan components is defined in Eq.~\eqref{eq:updown_rootbasis}.
The other matrix elements are similar, though with different form factors under the $d\theta$ integral. 
They are all proportional to $3j$ symbols or their squares and the relevant mathematical identities and relations have been previously derived in calculating the monopole scaling dimensions for the $\mathbb{CP}^{N_b-1}$ theory \cite{dyer_jhep_2015}; we make extensive use of their mathematical identities and results.
For $j\ge1$, the surviving magnetic mixed gauge-scalar kernel at $q_L=q_R$ is
\begin{equation}
    \vec{\mathcal{H}}_{\uparrow 3,j}^{B}(\omega_n)
      =\frac{N_b}{\sqrt2}\sum_{j',j''\ge q_+}
       \frac{s_B(j;j',j'')}{4E_{j',q_+}E_{j'',q_+}}
       \frac{2\Lambda}{\Lambda^2+\omega_n^2},
    \qquad \Lambda=E_{j',q_+}+E_{j'',q_+}.
    \label{eq:app_Hplus_explicit}
\end{equation}
The angular factor arises from
\begin{equation}
    2\pi\int_0^\pi d\theta\sin\theta\tan\frac\theta2\,
       F'_{0,j}(\theta)F_{q_+,j'}(\theta)F_{q_+,j''}(\theta)
       =\frac{(2j+1)\sqrt{j(j+1)}}{8\pi q_+}\,s_B(j;j',j''),
    \label{eq:app_sB_integral}
\end{equation}
where $s_B$ is given by
\begin{align}
    s_B&=\frac{(2j'+1)(2j''+1)}{8\pi\sqrt{j(j+1)}}
       \begin{pmatrix}j&j'&j''\\0&q_+&-q_+\end{pmatrix}
       (A^B_+-A^B_-),\\
    A^B_\lambda&=\varepsilon_\lambda(j,0)\Bigg[
       \varepsilon_\lambda(j'',q_+)
       \begin{pmatrix}j&j'&j''\\-\lambda&q_+&-q_++\lambda\end{pmatrix}
       +\varepsilon_{-\lambda}(j',q_+)
       \begin{pmatrix}j&j'&j''\\-\lambda&q_++\lambda&-q_+\end{pmatrix}
       \Bigg].
    \label{eq:app_sB_closed}
\end{align}

For $\vec{\mathcal{H}}_{\downarrow 3,j}^{\tau}(\omega_n)$, the vacuum contribution from the $q_-=0$ sector vanishes,
as the scalar density is even under charge conjugation whereas the temporal Cartan current is odd, so the two orientations of an unoccupied scalar loop cancel. 
A nonzero contribution therefore comes only from the Chern-Simons dressing, whose finite occupation $\xi_-$ resides entirely in the lowest internal mode $j'=0$. 
The angular-momentum selection rule then fixes $j''=j$, giving
\begin{equation}\label{eq:hT}
\begin{split}
    \vec{\mathcal{H}}^{\tau}_{\downarrow 3,j}(\omega_n)&=-\frac{iN_b\,\xi_-}{8\sqrt2\,\pi}\left(\frac{1}{E_{0,q_-}}\left[\frac{\Delta}{\Delta^2+\omega_n^2}-\frac{\Sigma}{\Sigma^2+\omega_n^2}\right]\right.\left.+\frac{1}{E_{j,q_-}}\left[\frac{\Delta}{\Delta^2+\omega_n^2}+\frac{\Sigma}{\Sigma^2+\omega_n^2}\right]\right),\\
    &\qquad\qquad\qquad\qquad\qquad \Delta,\Sigma=E_{j,q_-}\mp E_{0,q_-}.
\end{split}
\end{equation}

\paragraph{The charged matter block.}
In the charged sector, we illustrate the computation of one representative matrix element.
Taking the charged block (ignoring the Chern-Simons and contact contributions for now),
\begin{align}
   \mathcal K_{s+;s+}^{ab}(x,x') =2N_b\text{tr}\left[\left(J^-_s\vec{D}_{b}+\overleftarrow{\vec{D}_{b}}J^-_s\right)G(x',x)\left(J^+_s\vec{D}_{a}+\overleftarrow{\vec{D}_{a}}J^+_s\right)G(x,x')\right]\nonumber\\
        -\frac{ik}{4\pi}\epsilon^{\mu\nu}\text{sgn}(s)(\partial_{\tau'}-\alpha_{s})\delta(x-x'),
    \end{align}
we can simplify the above to obtain
\begin{align}
\lim_{x'\to 0}&\mathcal{K}_{L+;L+}^{ab}(x,x')
={}
\frac{N_b}{8}
\sum_{j,j'}
\frac{1}{E_{j,q_+}E_{j',q_-}}
\nonumber\\
&\resizebox{0.85\linewidth}{!}{$\displaystyle\begin{pmatrix}
        F''_{q_+j}F_{q_-j'}+F_{q_+j}F''_{q_-j'}-2F'_{q_+j}F'_{q_-j'} & -i\tan\frac{\theta}{2}q_R(F_{q_+j}F'_{q_-j'}-F'_{q_+j}F_{q_-j'})+iq_L\frac{F_{q_+j}F_{q_-j'}}{1+\cos\theta}\\
        i\tan\frac{\theta}{2}q_R(F_{q_+j}F'_{q_-j'}-F'_{q_+j}F_{q_-j'})-iq_L\frac{F_{q_+j}F_{q_-j'}}{1+\cos\theta} & \frac{1}{\sin\theta}(F_{q_+j}F'_{q_-j'}+F'_{q_+j}F_{q_-j'})+q_R^2 \tan^2\frac{\theta}{2} F_{q_+j}F_{q_-j'}
    \end{pmatrix}$}
\nonumber\\
&
\begin{pmatrix}
\cos\phi & \sin\phi\\
-\sin\phi & \cos\phi
\end{pmatrix}
\left(
\frac{e^{(-\alpha_+-E_{j,q_+})\tau}}
     {1-e^{-(E_{j,q_+}+\alpha_+)\beta}}
+
\frac{e^{(-\alpha_++E_{j,q_+})(\tau-\beta)}}
     {1-e^{-(E_{j,q_+}-\alpha_+)\beta}}
\right)
\nonumber\\
&
\left(
\frac{e^{(-\alpha_--E_{j',q_-})\tau}}
     {1-e^{-(E_{j',q_-}+\alpha_-)\beta}}
+
\frac{e^{(-\alpha_-+E_{j',q_-})(\tau-\beta)}}
     {1-e^{-(E_{j',q_-}-\alpha_-)\beta}}
\right)
\nonumber\\
&-
\frac{ik}{4\pi}
\begin{pmatrix}
0 &
(\partial_{\tau'}-\alpha_{L})\delta(x-x')
\\
-(\partial_{\tau'}-\alpha_{L})\delta(x-x')
&
0
\end{pmatrix}.
\end{align}

After some more computation, we can arrive at the expression for the matrix element
    \begin{equation}
\vec{\mathcal{K}}^{\lambda\lambda'}_{(L+),j}(\omega_n)
       =\frac{4\pi}{2j+1}\frac{N_b}{8}
       \sum_{j'\ge q_+}\sum_{j''\ge q_-}
       \frac{T_{-\lambda,-\lambda'}(j,j',j'')}{E_{j',q_+}E_{j'',q_-}}
       I_\tau(-\alpha_+,-\alpha_-,E_{j',q_+},E_{j'',q_-}).
    \label{eq:app_charged_closed}
\end{equation}
The angular factor is
\begin{equation}
\begin{gathered}
    T_{\lambda\lambda'}(j,j',j'')=-\frac{(2j+1)(2j'+1)(2j''+1)}{32\pi^2}\sum_{\eta=\pm}A^{(\eta)}_\lambda A^{(\eta)}_{\lambda'},\\
    A^{(\eta)}_\lambda=\varepsilon_\lambda(j,q_L)\left[\varepsilon_\lambda(j_2,q_2)\begin{pmatrix}j&j_1&j_2\\q_L-\lambda&q_1&-q_2+\lambda\end{pmatrix}+\varepsilon_{-\lambda}(j_1,q_1)\begin{pmatrix}j&j_1&j_2\\q_L-\lambda&q_1+\lambda&-q_2\end{pmatrix}\right],
\end{gathered}
\label{eq:app_T_closed}
\end{equation}
with $(q_1,j_1;q_2,j_2)=(-q_-,j'';q_+,j')$ for $\eta=+$ and $(-q_+,j';q_-,j'')$ for $\eta=-$. We identified this form by fitting direct numerical quadrature of the angular integrals over a wide range of angular momenta and charges, and it agrees with direct quadrature to about $10^{-13}$.
\paragraph{The Chern-Simons and seagull contact contributions.}
The Chern-Simons contribution in Eq.~\eqref{eq:app_cs_position} is a local contact term. 
In the neutral sector, it takes a particularly simple form
\begin{equation}
\mathcal{K}_{(\uparrow/\downarrow)3;(\downarrow/\uparrow)3;\rm CS}^{a'\tau}(x,x')=-\frac{ik}{4\pi}\epsilon^{\tau a'b'}\partial_{b'}\delta(x-x')
\implies
    \vec{\mathcal{K}}_{(\uparrow/\downarrow)3;(\downarrow/\uparrow)3;\rm CS,j}^{\tau B}(\omega_n)=-\frac{ik}{4\pi}\sqrt{j(j+1)}.
\end{equation}
In the evaluation of its matrix elements, before taking any of the $\vec{C}$'s to be at the north pole, we first write out its full form \begin{align}
&{(\vec{\mathcal{K}}_{s+;s+;\rm CS})}^{\lambda\lambda'}_j(\omega_n)\nonumber\\&=\frac{1}{(2j+1)\beta}\sum_{m=-j}^{j}\int d^3x\,d^3x'\nonumber\\&\qquad
\mathbf{C}^{\lambda*}_{a;(-q_s) jm}(x)e^{i\omega_n\tau}{(\mathcal{K}_{s+;s+;\rm CS}})^{aa'}(x,x')\mathbf{C}^{\lambda'}_{a';(-q_s) jm}(x')
e^{-i\omega_n\tau'}.
\end{align}
In the root basis,
\begin{equation}
    {\mathcal{K}_{s+;s+;\rm CS}}^{\mu\nu}(x,x')=-\frac{ik}{4\pi}\text{sgn}(s)\,\epsilon^{\mu\nu\rho}\vec{D}_{\mathcal{A}_{s}\rho'}\delta(x-x').
\end{equation}
For the two spatial indices,
$\epsilon^{ab\rho}\vec{D}_{\mathcal{A}_s\rho'}\rightarrow i\Omega_{s, n}\epsilon^{ab}$
and, using $\mathbf{C}^{\lambda}_{\phi}=+i\lambda\mathbf{C}^{\lambda}_{\theta}$, we find
the coincident angular contraction obeys
\begin{equation}
    \sum_m\int d\Omega\,\epsilon^{ab}
       \vec{C}^{\lambda*}_{a;qjm}\vec{C}^{\lambda'}_{b;qjm}
       =2i\lambda\varepsilon_\lambda(j,q)^2(2j+1)\delta_{\lambda\lambda'}.
\end{equation}
Evaluating this at $q=-q_s$ gives
\begin{equation}
 \vec{\mathcal{K}}_{s+;s+;\rm CS,j}^{\lambda\lambda'}(\omega_n)
       =+\frac{ik}{2\pi}\sgn(s)\lambda\varepsilon_\lambda(j,-q_s)^2
          \Omega_{s,n}\delta_{\lambda\lambda'}.
    \label{eq:app_cs_helicity}
\end{equation}
Using $\epsilon^{ab}\vec{D}_a\vec{C}_b^\lambda=-i\lambda\varepsilon_\lambda^2Y_{qjm}$ for the mixed temporal components similarly yields, at $q=-q_s$,
\begin{align}
  \vec{\mathcal{K}}_{s+;s+;\rm CS,j}^{\tau\lambda'}
       &=-\frac{k}{4\pi}\sgn(s)\lambda'\varepsilon_{\lambda'}(j,-q_s)^2,
    & \vec{\mathcal{K}}_{s+;s+;\rm CS,j}^{\lambda\tau}
       &=+\frac{k}{4\pi}\sgn(s)\lambda\varepsilon_\lambda(j,-q_s)^2,\\
 \vec{\mathcal{K}}_{s+;s+;\rm CS,j}^{\tau\tau}&=0.
    \label{eq:app_cs_other}
\end{align}
The one additional contact term is the seagull term in $2\delta(x,y)g^{\mu\nu}        \left\langle\mathcal{V}_{s,a;t,b}\right\rangle$ in the gauge fluctuations kernel $\mathcal{K}^{\mu\nu}_{sa;tb}$.
If the gauge field $(s,t)$ legs satisfy $s=t$, $\langle\mathcal{V}\rangle$ is proportional to the saddle point equations for $\mu$ and vanishes, while if $s\ne t$, both gauge fields must be in the Cartan component, $a=b=3$. In that case, the contact term is $S=\frac{N_b}{16\pi}(\Sigma_+-\Sigma_-)$, where
\begin{equation}
\Sigma_\pm=\sum_{j\geq q_\pm}\frac{d_j}{E_{j,q_{\pm}}}\frac{\sinh\beta E_{j,q_{\pm}}}{\cosh\beta E_{j,q_{\pm}}-\cosh\beta\alpha_\pm}.
\end{equation}
In the $\uparrow/\downarrow$ basis $S$ is diagonal: it enters $\vec{\mathcal K}^{BB}_{\uparrow3;\uparrow3}$ as $+S$ and $\vec{\mathcal K}^{BB}_{\downarrow3;\downarrow3}$ as $-S$.

\subsection{Assembling $\Delta^{(1)}$}
The monopole scaling dimension is the vacuum-subtracted zero-temperature free energy,
\begin{equation}
\begin{split}
    \Delta_{q_L,q_R}^{(1)}
      &=\lim_{\beta\to\infty}
        \left[(F_{\rm fluc}[\mathcal{A},\mu]+F_{\rm FP}[\mathcal{A}])
              -(F_{\rm fluc}[0,0]+F_{\rm FP}[0])\right],
\end{split}
\end{equation}
where the vacuum reference is evaluated at its own saddle, $q_L=q_R=\alpha_L=\alpha_R=\mu=0$ and $\xi_\pm=0$, with the same $N_b$ and $\kappa$ as the monopole calculation.

It remains to combine the gauge-fixed fluctuation determinants with the
Jacobian associated with restricting the functional integral to the background gauge space and with the Faddeev-Popov determinant.
We denote the diagonalized full matter kernel $\mathcal{M}$ as $\vec{\mathcal{M}}=\vec{\mathcal{M}}_{\rm neutral}+\vec{\mathcal{M}}_{\rm charged}$, a combination of its respective neutral and charged components under the background saddle $\mathcal{A}$.
In both the neutral and
charged sectors, the Ward identities imply that the component eliminated by
the gauge condition contains no independent dynamical information.
In the neutral Cartan sector, we then take the projected kernel $P_0^\dagger \vec{\mathcal{M}}_{\rm neutral} P_0$, with $P_0$ defined in Eq.~\eqref{eq:app_P0}.
Note however, that the gauge condition can be used to eliminate the longitudinal
$a_{3,E}$ component in terms of $a_{3,\tau}$.
Using the Ward identities, the projected
kernel $P_0^\dagger\vec{\mathcal{M}}_{\rm neutral} P_0$
factorizes into the truncated kernel
$\vec{\mathcal{M}}_{\rm{neutral}}^{\rm{trunc}}$ obtained by deleting the $E$ rows and columns,
up to purely multiplicative factors involving
\begin{equation}
    \Gamma_{{\rm FP},0}=\omega_n^2+j(j+1),
\end{equation}
the neutral ghost eigenvalue.
These factors cancel against the neutral Faddeev--Popov determinant after the
Jacobian from imposing the gauge condition is included.  The net result is a contribution to the free energy of the form
\begin{equation}
    \log\frac{\det\vec{\mathcal{M}}_{\rm{neutral}}^{\rm{trunc}}}
    {[j(j+1)]^2}
\end{equation}
at each momentum $j$.
At $q_L=q_R$, this parity symmetry further block-diagonalizes the $E$-deleted $\vec{\mathcal{M}}_{\rm{neutral}}^{\rm{trunc}}$ into the even block
\begin{equation}
       \vec{\mathcal{M}}_{\rm{neutral,even}}^{\rm{trunc}}=\begin{pmatrix}
      \vec{\mathcal{D}}_j&i(\vec{\mathcal{H}}_{\uparrow3,j}^{B})^T&i(\vec{\mathcal{H}}_{\downarrow3,j}^\tau)^T\\
      i\vec{\mathcal{H}}_{\uparrow3,j}^B&\vec{\mathcal{K}}_{\uparrow3;\uparrow3,j}^{BB}&-i c_j\\
      i\vec{\mathcal{H}}_{\downarrow3,j}^\tau&-i c_j& \vec{\mathcal{K}}_{\downarrow3;\downarrow3,j}^{\tau\tau}
      \end{pmatrix},
    \qquad c_j=\frac{k}{4\pi}\sqrt{j(j+1)},
    \label{eq:app_neutral_even}
\end{equation}
and the odd block over $(\tau_\uparrow,B_{\downarrow})$, whose determinant is
\begin{equation}
    \mathcal O_j= \vec{\mathcal{K}}_{\uparrow3;\uparrow3,j}^{\tau\tau}\vec{\mathcal{K}}_{\downarrow3;\downarrow3,j}^{BB}+c_j^2.
    \label{eq:app_neutral_odd}
\end{equation}
Thus the longitudinal $E$ modes do not appear explicitly in the final mode
sum, although their effect is already contained in the residual
$[j(j+1)]^{-2}$ factor.

In the charged root sectors, the gauge condition can be similarly used to eliminate the
temporal component $a_\tau$. 
The Ward identities then reconstruct the full projected
$(\tau,+,-)$ kernel from its similarly truncated (purely spatial) helicity block
$\vec{\mathcal{M}}_{\rm charged}^{\rm trunc}$, and the projected determinant factorizes as
\begin{equation}
    \left(\frac{\Gamma_{{\rm FP},s}}{\Omega_{s,n}^2}\right)^2
    \det\vec{\mathcal{M}}_{\rm charged}^{\rm trunc},
    \qquad
    \Gamma_{{\rm FP},s}
    =
    \Omega_{s,n}^2+j(j+1)-q_s^2,
\end{equation}
with $\Gamma_{{\rm FP},s}$ the charged ghost eigenvalue.
After including the gauge field Jacobian, the factor
$\Gamma_{{\rm FP},s}$ is cancelled exactly by the charged
Faddeev--Popov determinant.  The remaining $\Omega_{s,n}^{-2}$ factor,
together with the non-unit normalization
$n_+^2n_-^2=4\varepsilon_+^2\varepsilon_-^2$ of the vector monopole
harmonics, gives
\begin{equation}
        2\,{\rm Re}\log\left[
    \frac{\det \vec{\mathcal{M}}_{\rm charged}^{\rm trunc}}
    {4\varepsilon_+^2\varepsilon_-^2\Omega_{s,n}^2}
    \right].
\end{equation}
Consequently the entire mode sum contributing to the subleading scaling dimension is reduced to
\begin{equation}
\begin{split}
    F_{\rm fluc}[\mathcal{A},\mu]+F_{\rm FP}[\mathcal{A}]
      =\frac1{2\beta}\sum_{n\in\mathbb Z}\Bigg\{&
      \log\mathcal D_0
      +\sum_{j\ge1}d_j\log
          \frac{\det\vec{\mathcal{M}}^{\rm{trunc}}_{\rm{neutral,even}}\,\mathcal O_j}{[j(j+1)]^2}\\
      &+\sum_{s=L,R}\sum_{j\in\mathcal{J}_s}d_j\,
        2\operatorname{Re}\log\left[
          \frac{\det \vec{\mathcal{M}}^{\rm{trunc}}_{\rm{charged}}}
          {4\varepsilon_+^2\varepsilon_-^2\Omega_{s,n}^2}\right]
      \Bigg\}.
    \label{eq:app_mode_sum}
    \end{split}
\end{equation}
In the above, we have suppressed the $j,s$ dependence of $\vec{\mathcal{M}}$ for ease of notation. The last term sums over a set of $\mathcal{J}_s$, defined by $j=q_s,q_s+1,\cdots$, except for the boundary case $j=q_s$, in which
the kernel reduces to a single element $\vec{\mathcal{K}}_{j=q_s}^{(s),--}$, since $\vec{C}^+_{(-q_s),q_s,m}=0$.
\subsection{Ultraviolet regularization}
\label{app:regularization}
In the first-order calculation, there are two important regularization steps needed to extract the universal free energy: the $(j',j'')$ sums within each kernel, and the outer frequency ($\omega$) integral and angular momentum ($j$) sum.
Ordinarily, one would regularize the matrix kernel entries by $\zeta$-function regularization, as we did for the leading order calculation.
However, the fluctuation kernels entering the Gaussian determinant are considerably more
complicated than the spectral sums appearing at leading order.
In particular,
each matrix element is itself a double sum over internal angular momenta
$j',j''$, involving scalar energies, temporal integrals, and angular overlap
coefficients.  
These expressions do not in general admit a useful closed form
to which the usual analytic $\zeta$-function regularization can be applied
directly. 
In principle, one could follow previous treatments and derive a large-angular-momentum expansion analytically, isolate the divergent terms, and subtract them mode by mode. 
Instead, we implement the same finite-part prescription numerically, by evaluating the regulated expressions at a finite cutoff and extracting their asymptotic divergent and cutoff-independent pieces from the large-cutoff behavior. 
There are two distinct ultraviolet limits, which we regulate in
turn.

The internal angular momenta are restricted by Clebsch-Gordan selection rules.  We organize each double sum into sequences, or ladders, of fixed
\begin{equation}
    u=j''-j',\qquad x=j'+\frac12.
\end{equation}
On ladder $u$, $x$ runs over $x_0^u+\mathbb Z_{\ge0}$.  If the summand tends to a constant $c_u$, its regulated value is
\begin{equation}
    K_\zeta=\sum_u\left[
       \sum_{x\in x_0^u+\mathbb Z_{\ge0}}(K_u(x)-c_u)
       +c_u\zeta(0,x_0^u)\right],
    \qquad \zeta(0,x_0)=\frac12-x_0.
    \label{eq:app_ladder_reg}
\end{equation}
In this routine, we find the neutral $BB$ kernel contains a linear ultraviolet divergence with coefficient $-N_b/(8\pi)$ in our normalization. This form is the expected local short-distance divergence of the scalar current-current correlator and is independent of the monopole background and external quantum numbers. 
The same coefficient is obtained from the charged sector after accounting for the normalization of the vector monopole harmonics, providing a check on our numerics.
The local contact terms are added after this subtraction.
We remark that this method is preferable to imposing a sharp cutoff and subtracting another kernel having the same linear divergence, in which case one will have to be careful matching the endpoint terms depending on whether the sums of the kernel entries run over integer or half-integer lattices.

After gathering the physical mode logarithms in Eq.~\eqref{eq:app_mode_sum}, the remaining ultraviolet limit concerns the external $j$ and $\omega$. 
We set $x=j+1/2$ (so $d_j=2x$) and define $E^2=x^2+\omega^2$ for the regulator only.
For a rotationally invariant asymptotic summand $L(E)$,
\begin{equation}
    \frac12\int_{-\infty}^{\infty}\frac{d\omega}{2\pi}
      \int_0^\infty dx\,2xL(E)
       =\frac1\pi\int_0^\infty dE\,E^2L(E).
    \label{eq:app_outer_measure}
\end{equation}
We therefore regularize by the smooth, isotropic factor
\begin{equation}
    e^{-sE^2},\qquad E^2=(j+\tfrac12)^2+\omega^2,\qquad s>0.
    \label{eq:outer_reg_main}
\end{equation}
The monopole and vacuum terms are evaluated on their own allowed angular-momentum lattices with the same prescription. 
The large-$E$ behavior of $L(E)$ is useful as a numerical aid, as isolating its asymptotic structure before the heat-kernel fit reduces large ultraviolet cancellations and substantially improves the stability of the finite-part extraction.
The common leading ultraviolet behavior of the monopole and vacuum sectors is isolated and subtracted (and agrees to high precision), while any finite contributions carried by the subtracted terms are added back explicitly. The remaining heat sum then has the form
\begin{equation}
    S(s)=\frac a s+b_L\frac{\log s}{\sqrt s}
          +\frac b{\sqrt s}+c\log s+d
          +\mathcal O(\sqrt s\log s),\qquad
    \Delta^{(1)}=d.
    \label{eq:app_heat_law}
\end{equation}

The $s^{-1/2}\log s$ term originates from the lowest charged angular momentum component $j=q_s$, and its coefficient is known in closed form, $b_L=\sum_s(2q_s+1)/(4\sqrt\pi)$.
Similarly, the kernel-independent measure terms are evaluated analytically under the same heat-kernel regulator; their divergent parts are subtracted and their finite contributions are retained explicitly.
In the fit, the coefficients $a$, $b_L$ and $c$ are fixed to their derived values. Only $d$ and the subleading terms are fitted over a range of $s$ windows and fit bases, with $b$ taken from a separate fit of the summand's $1/E^2$ tail. The result is then extrapolated in the inner cutoff.

Under this routine, the vacuum contribution regularizes to zero, and
the final result is
\begin{equation}
    \Delta^{(1)}\approx -2.52\qquad(q_L=q_R=\tfrac12,\ \kappa=2).
\end{equation}

Every quantity entering the extraction is an exact mode sum or a deterministic quadrature, so the fit residuals are truncation of an asymptotic series rather than noise, and we characterize the precision by the stability of the result under changes of the numerical inputs. Changing one input at a time and repeating the whole extraction moves the $q_L=q_R=\frac12$ result by a total of $0.01$ when we sum over the numerical inputs available to us. Therefore, we estimate that our result is stable to about $0.01$.

\clearpage

  \bibliographystyle{JHEP}
  \bibliography{refs}

\end{document}